\pdfoutput=1
\documentclass[conference]{IEEEtran}
\IEEEoverridecommandlockouts

\usepackage{cite}%
\usepackage{microtype}%
\usepackage{graphicx}%
\usepackage{multirow}%
\usepackage{amsmath,amssymb,amsfonts}%
\usepackage{xcolor}%
\usepackage{booktabs}%
\usepackage{array}%
\usepackage{adjustbox}%
\usepackage{algorithm}%
\usepackage{algorithmicx}%
\usepackage[noend]{algpseudocode}%
\usepackage{tikz}%
\usetikzlibrary{arrows.meta,positioning,fit,calc}%
\usepackage{pgfplots}%
\pgfplotsset{compat=1.17}%
\usepgfplotslibrary{groupplots}%
\usepackage[many]{tcolorbox}%
\usepackage{textcomp}%
\usepackage{xurl}%
\usepackage{hyperref}%
\hypersetup{colorlinks=true, linkcolor=blue, urlcolor=blue, citecolor=black, bookmarksdepth=4,
  pdftitle={Behavioral Model Disagreement for Black-Box Test Input Prioritization of Deep Neural Networks},
  pdfauthor={Tiancheng Ma, Sheikh Md. Mushfiqur Rahman, Nasir U. Eisty}}

\newcommand{\lbtf}{LBT$_F$}
\newcommand{\lbtd}{LBT$_D$}

\definecolor{figblue}{HTML}{257DE0}
\definecolor{figorange}{HTML}{F47230}
\definecolor{figaqua}{HTML}{00B894}
\definecolor{figink}{HTML}{404040}
\newcommand{\figsmall}{\fontsize{7.5}{9}\selectfont}
\pgfplotsset{
  figaxis/.style={axis lines=left, axis line style={-, draw=black!35}, tick align=outside, tick style={draw=black!35},
    grid=major, grid style={draw=black!9, line width=0.3pt}, label style={font=\footnotesize},
    tick label style={font=\figsmall}, title style={font=\footnotesize, yshift=-1mm},
    legend style={draw=none, font=\footnotesize, /tikz/every even column/.append style={column sep=2.5mm}}, legend cell align=left},
  figrandom/.style={draw=black!35, line width=0.7pt},
  figref/.style={draw=black!55, line width=0.6pt, dash pattern=on 4pt off 2.5pt}}

\newtcolorbox{dashedbox}{colback=gray!8, colframe=gray!45, boxrule=0.4pt, arc=1.5pt,
    left=4pt, right=4pt, top=3pt, bottom=3pt}
\newcommand{\runin}[1]{\textbf{\textit{#1.}}}

\algrenewcommand{\algorithmiccomment}[1]{\unskip\nobreak\hfill\penalty50\hspace*{\fill}\mbox{$\triangleright$ #1}}
\newcommand{\tabnote}[1]{\par\vspace{3pt}\parbox{\linewidth}{\footnotesize #1}}

\begin{document}

\title{Behavioral Model Disagreement for Black-Box Test Input Prioritization of Deep Neural Networks}

\author{\IEEEauthorblockN{Tiancheng Ma}
\IEEEauthorblockA{\textit{University of Tennessee}\\
Knoxville, USA \\
tma10@vols.utk.edu}
\and
\IEEEauthorblockN{Sheikh Md. Mushfiqur Rahman}
\IEEEauthorblockA{\textit{University of Tennessee}\\
Knoxville, USA \\
srahma14@vols.utk.edu}
\and
\IEEEauthorblockN{Nasir U. Eisty}
\IEEEauthorblockA{\textit{University of Tennessee}\\
Knoxville, USA \\
neisty@utk.edu}
}

\maketitle

\begin{abstract}
Testing deep neural networks (DNNs) with label-only access presents 
a fundamental challenge: the available supervision comes from the 
potentially faulty model itself. Existing test input prioritization 
techniques predominantly rely on model internals or softmax 
probabilities, limiting their applicability under restricted access. 
We present LBT, a learning-based testing approach that trains 
two behavioral models using unlabeled seed inputs and predictions 
of the model under test (MUT), ranking test inputs by their 
disagreement with the MUT's predicted label. We evaluate LBT across 
ten MUTs, five datasets, and 87 candidate sets, including held-out 
studies on adversarial inputs and natural corruptions. LBT detects 
significantly more faults than 11 equal-access comparators, although 
its advantage over the strongest comparator is modest (fault detection rate: 0.891 vs. 0.875 on attacks, 0.864 vs. 0.839 on corruptions). Compared with ten 
greater-access techniques, LBT performs better on adversarial 
inputs, particularly gradient-based attacks, but shows no 
significant advantage over the strongest techniques on natural 
corruptions, where PRIMA (white-box, using labeled data) performs better. Our analysis reveals 
that disagreement with the MUT is more informative than uncertainty 
within the behavioral models. Ground-truth supervision improves 
fault detection by 0.02--0.03 on average, with larger gains for 
inaccurate MUTs, revealing the risk of inheriting their errors. 
Furthermore, effective prioritization does not necessarily imply 
accurate fault-count estimation. Because we simplified the original 
approach after examining the held-out results, the final evaluation 
is post hoc. These findings demonstrate the potential and 
limitations of learning from a black box's own predictions to 
guide testing without human-labeled training data.
\end{abstract}


\section{Introduction}
\label{sec:introduction}

Deep neural networks (DNNs) underpin applications such as autonomous 
driving \cite{bojarski2016end}, image classification 
\cite{he2016deep}, and speech recognition \cite{xiong2016achieving}. 
Despite their widespread adoption, their decision logic is distributed 
across large numbers of neurons 
\cite{xie2022npc,gerasimou2020importance}, making their behavior 
difficult to analyze. DNNs remain susceptible to adversarial inputs 
and distribution shifts 
\cite{zhang2020towards,hendrycks2019benchmarking}, with potentially 
severe consequences in safety-critical applications 
\cite{davies2019tesla,ziegler2016google}. A central challenge in 
testing these systems is the cost of establishing test oracles: 
although executing a model on thousands of candidate inputs is 
relatively inexpensive, determining whether its predictions are 
correct often requires costly human annotation 
\cite{feng2020deepgini,shi2021empirical}.

Test input prioritization addresses this challenge by ranking 
candidate inputs so that misclassified inputs, referred to as faults 
in this study, are inspected earlier 
\cite{feng2020deepgini,wang2021prioritizing,gao2022adaptive,li2024datis}. 
Existing techniques predominantly exploit information beyond the 
predicted label, including neuron activations 
\cite{pei2017deepxplore,ma2018deepgauge,kim2019guiding,li2024datis}, 
softmax probabilities 
\cite{feng2020deepgini,gao2022adaptive,shen2020multiple}, and model 
weights \cite{wang2021prioritizing}. However, deployed DNNs, 
particularly third-party models accessed through restricted APIs, 
may expose only their predicted labels 
\cite{tramer2016stealing,brendel2018decision}. Under such restrictions, 
testers face two practical questions: which inputs should they label, 
and how many should they label?

Label-only testing presents a fundamental challenge: the available 
supervision comes from the same potentially faulty system that must 
be tested. Learning-based testing offers a promising direction by 
constructing behavioral models from a system's observable 
input--output behavior and exploiting discrepancies to guide testing 
\cite{walkinshaw2010increasing}. Existing approaches, however, 
typically focus on generating new test inputs, sometimes requiring 
learned models to be encoded into logical constraints for SMT 
solving \cite{sharma2021mlcheck}. An alternative is to apply existing 
prioritization techniques to a learned approximation of the model 
under test (MUT). Yet uncertainty in a learned model indicates 
where that model hesitates, not necessarily where the MUT errs. 
Moreover, learning from the MUT's predictions risks reproducing 
its errors. These observations motivate our central research 
question: \emph{To what extent can behavioral models learned 
exclusively from a DNN's predicted labels support effective test 
input prioritization, and what are the costs and limitations of 
restricted model access?}

We present LBT, a learning-based testing approach that exploits 
behavioral disagreement to prioritize test inputs under label-only 
access. LBT trains two behavioral models (BMs) using unlabeled 
seed inputs and the corresponding labels returned by the MUT. 
Rather than measuring uncertainty within the BMs, LBT measures 
their disagreement with the MUT by computing the probability 
mass they assign to classes other than the MUT's predicted label. 
The underlying intuition is that independently trained models 
may not reproduce the same errors, even when they learn from 
the same supervision. LBT supports both fault-first and 
diversity-aware prioritization and provides a heuristic estimate 
of the labeling budget.

Disagreement with auxiliary models has previously been exploited 
for test input selection \cite{ma2021selecting}, adversarial example 
detection \cite{han2025prediction}, and model accuracy estimation 
\cite{chen2021detecting}. Unlike these approaches, which train 
auxiliary models using ground-truth labels, LBT learns exclusively 
from the predictions of the MUT. This distinction eliminates the 
need for human-labeled training data but raises an empirical 
question: whether behavioral models can expose errors in the 
system from which they learn.

We investigate this question across ten MUTs, five datasets, 
and 87 candidate sets, including two held-out studies with written 
protocols covering adversarial inputs and natural corruptions. 
Under equal label-only access, LBT detects significantly more 
faults than 11 adapted prioritization techniques, although its 
advantage over the strongest comparator is modest and is not 
statistically significant at small labeling budgets. Compared 
with ten standard techniques requiring greater model access, 
LBT performs better on held-out adversarial inputs, primarily 
those generated by gradient-based attacks, but offers no 
significant advantage over the strongest techniques on natural 
corruptions, where PRIMA performs better 
(Section~\ref{sec:rq1}). Our analysis further reveals that 
behavioral disagreement is more informative than BM uncertainty, 
while ground-truth supervision improves fault detection by 
0.02--0.03 on average, with larger improvements for inaccurate 
MUTs (Section~\ref{sec:rq4}). We also find that effective 
prioritization does not necessarily imply accurate labeling 
budget estimation. Because the approach was simplified after 
examining the held-out results, the evaluation of the final 
design is post hoc; Section~\ref{sec:design} discusses the 
implications for interpreting our findings.

This paper makes four contributions.
\begin{itemize}

\item \textbf{Behavioral disagreement under label-only access.}
A learning-based testing approach that transforms disagreement 
between a label-only MUT and two learned BMs into fault-first 
and diversity-aware prioritization orders and a suggested 
labeling budget, without requiring model internals, output 
probabilities, human-labeled training data, or SMT solving 
(Section~\ref{sec:methodology}).

\item \textbf{Empirical evaluation under equal access.}
An adaptation of 11 published prioritization techniques to 
label-only access and a comparative evaluation that characterizes 
the effectiveness and limitations of behavioral disagreement 
across adversarial inputs, natural corruptions, and labeling 
budgets (Sections~\ref{sec:comparators} and \ref{sec:rq1}).

\item \textbf{Characterization of the costs and limitations of 
restricted access.}
An empirical investigation of the effects of restricted model 
access, imperfect supervision, behavioral model uncertainty, 
and disagreement-based labeling budget estimation, including 
comparisons with ten greater-access techniques and BMs trained 
on ground-truth labels.

\item \textbf{Replication package.}
A collection of experimental inputs, models, results, protocols, 
and scripts that enables reproduction of every table and result 
figure without a GPU.

\end{itemize}

\section{Related Work}
\label{sec:related}
Our work relates to test input prioritization for DNNs, disagreement between models, and learned models of black-box systems. Table~\ref{tab:related} compares representative approaches by the access they require to the MUT and to other data, and Hu et al.~\cite{hu2024test} survey test optimization for DNNs.

\begin{table*}[t]
\centering
\caption{Comparison with related approaches: access to the MUT and to other data, mechanism, and output}
\label{tab:related}
\footnotesize
\begin{tabular}{@{}>{\raggedright\arraybackslash}p{3.4cm} >{\raggedright\arraybackslash}p{4.4cm} >{\raggedright\arraybackslash}p{5.0cm} >{\raggedright\arraybackslash}p{3.6cm}@{}}
\toprule
Approach & Access & Mechanism & Output \\
\midrule
DeepGini, MaxP, PE & Softmax & Output uncertainty & Ranking \\
ATS, MCP & Softmax & Coverage of decision boundaries & Ranking or selection \\
NAC, NBC, KDE, DSA, DATIS & Activations, training data & Coverage, novelty, or neighborhood uncertainty & Ranking \\
PRIMA & Model, labeled data & Input and model mutation, learned ranker & Ranking \\
Wang et al.~\cite{wang2019adversarial} & Model & Mutation of the MUT, sequential test & Detection per input \\
Chen et al.~\cite{chen2021detecting} & Labels, labeled training data & Disagreement with a self-trained ensemble & Error detection, accuracy estimate \\
Ma et al.~\cite{ma2021selecting} & Labels, labeled training data & Disagreement with models trained on data slices & Selection \\
DECIDER, ReMaP & Features, labeled training data, foundation model & Comparison with a model or feature space based on the foundation model & Detection per input, ranking \\
PID & Labels, auxiliary model of the task & Disagreement with the auxiliary model & Detection per input \\
MLCheck & Labels & Learned model, SMT solving & Generated inputs \\
\midrule
LBT (ours) & Labels, unlabeled seed inputs & Disagreement with models learned from these labels & Ranking, order, and suggested budget \\
\bottomrule
\end{tabular}
\end{table*}

\runin{Uncertainty-based prioritization} Test case prioritization reveals faults early under a limited budget \cite{rothermel2001prioritizing}, which for DNNs is primarily the cost of labeling \cite{feng2020deepgini, shi2021empirical}. DeepGini \cite{feng2020deepgini} ranks inputs by the Gini impurity of the MUT's softmax output, while MaxP \cite{ma2021test} and prediction entropy (PE) \cite{shannon1948mathematical} use its maximum and its entropy. Such simple measures are strong baselines \cite{weiss2022simple} and improve further when they include an input's neighbors \cite{bao2023defense}. ATS \cite{gao2022adaptive} selects inputs whose outputs cover different regions near the decision boundaries, MCP \cite{shen2020multiple} distributes the selection over the boundaries between pairs of classes, and DeepGD \cite{aghababaeyan2024deepgd} combines uncertainty with the diversity of the inputs' features. Uncertainty also guides the selection of follow-up tests in metamorphic testing \cite{arrieta2022multi}. Although these techniques are often called black-box, they require the full probability vector. Selection based on feature diversity alone requires no output of the MUT \cite{aghababaeyan2023black}, but does not estimate which inputs are misclassified. Unlike these approaches, LBT estimates misclassification from the MUT's predicted label alone.

\runin{Coverage- and density-based prioritization} Neuron coverage \cite{pei2017deepxplore} and the criteria of DeepGauge \cite{ma2018deepgauge} rank inputs by the neurons they activate, but correlate only weakly with fault detection \cite{ma2021test, weiss2022simple}. Surprise adequacy \cite{kim2019guiding} and kernel density estimation \cite{feinman2017detecting} measure how far an input's activations lie from the training data, and DATIS \cite{li2024datis} estimates uncertainty from an input's neighbors among the training inputs in the MUT's feature space. DuFP \cite{li2026ambiguity} combines the ambiguity between classes in this space with the atypicality of an input within its predicted class, and CertPri \cite{zheng2023certpri} ranks inputs by their certified movement cost, estimating the gradients for black-box models. Li et al.~\cite{li2019boosting} sample inputs conditioned on the last hidden layer to estimate a model's accuracy with few labels, and dropout randomization \cite{feinman2017detecting} executes the MUT stochastically. While most of these techniques require white-box access and the training data, LBT reads the internals only of the models that it learns itself.

\runin{Mutation-based and learned rankings} DeepMutation \cite{ma2018deepmutation} defines mutation operators for DNNs to assess the adequacy of a \emph{test set}, and MuFF \cite{kim2025muff} proposes more stable and sensitive operators. PRIMA \cite{wang2021prioritizing} mutates the inputs and the MUT and learns a ranking from labeled data, while GraphPrior \cite{dang2023graphprior} applies model mutation to graph neural networks. TestRank \cite{li2021testrank} learns a ranking from the similarity between unlabeled and labeled inputs. Wang et al.~\cite{wang2019adversarial} observe that adversarial and misclassified samples change their label under mutation of the MUT more often than normal samples do, and use a sequential probability ratio test (SPRT) to decide for each input at runtime. In contrast to these approaches, LBT requires neither the MUT itself nor labeled data.

\runin{Disagreement between models} Differential testing interprets the disagreement between systems with the same purpose as a sign of a fault, and DeepXplore \cite{pei2017deepxplore} applies this principle to several DNNs trained for the same task. Ma et al.~\cite{ma2021selecting} select the test inputs on which the MUT's label differs from that of models trained on slices of its training data. Chen et al.~\cite{chen2021detecting} train an ensemble by self-training so that it disagrees with a given model where that model errs, estimating the model's accuracy as the share of unlabeled inputs that are not flagged. PID \cite{han2025prediction} detects adversarial examples by the probability that an auxiliary model of the same task assigns to the label of the attacked model. MetaSel \cite{abbasishahkoo2025metasel} selects tests for a fine-tuned DNN by comparing it with its pretrained parent. DECIDER \cite{subramanyam2024decider} detects failures by the disagreement between a classifier and a version of it that is debiased with foundation models, and the concurrent ReMaP \cite{li2026reference} fuses the MUT's own uncertainty with the uncertainty in the feature space of a foundation model. Our disagreement score has the same form as that of PID, and our labeling budgets build on the same idea as the estimate of Chen et al.~\cite{chen2021detecting}. Unlike these approaches, LBT assumes neither ground-truth training labels nor a second model of the task, because it learns its models, one of them on pretrained features, from the MUT's own labels. LBT also goes beyond detecting or selecting individual inputs: it ranks them, suggests how many of them to label, and distributes the labeling over fault types.

\runin{Learned models of black-box DNNs} Papernot et al.~\cite{papernot2017practical} train a substitute of a label-only DNN to craft transferable adversarial examples. Label or prediction queries suffice to approximate deployed models \cite{tramer2016stealing}, and pretrained features make such copies far more query-efficient \cite{orekondy2019knockoff}. Rather than using the learned model to attack the target, LBT uses it to test the target.

\runin{Learning-based testing} Learning-based testing originates from Budd and Angluin~\cite{budd1982two} and Weyuker~\cite{weyuker1983assessing}, who framed testing as inference from observed behavior. It searches for inputs that distinguish a learned model from the system under test \cite{bergadano1996testing} and refines the model with counterexamples \cite{fraser2012behaviourally, papadopoulos2015black}. Behavioral models include decision trees \cite{papadopoulos2015black, fraser2015assessing, briand2009using, sharma2020higher}, polynomial models \cite{meinke2010learning}, and neural networks \cite{sharma2021mlcheck}. Walkinshaw and Fraser~\cite{walkinshaw2017uncertainty} apply query by committee \cite{seung1992query} to testing: they generate the inputs on which models inferred by genetic programming disagree most with each other. Most approaches encode the model into constraints and use SMT solvers to find property violations \cite{sharma2021mlcheck, sharma2020higher}, limiting their scalability. LBT instead measures the disagreement between the learned models and the MUT directly from the models' outputs, and it selects and orders existing inputs rather than synthesizing new ones.

In summary, existing approaches for DNNs obtain the disagreement from models trained on ground-truth labels or from access to the MUT's internals. LBT obtains it from a label-only MUT and uses it to rank test inputs, to reveal different fault types early, and to suggest a labeling budget.

\section{Approach}
\label{sec:methodology}
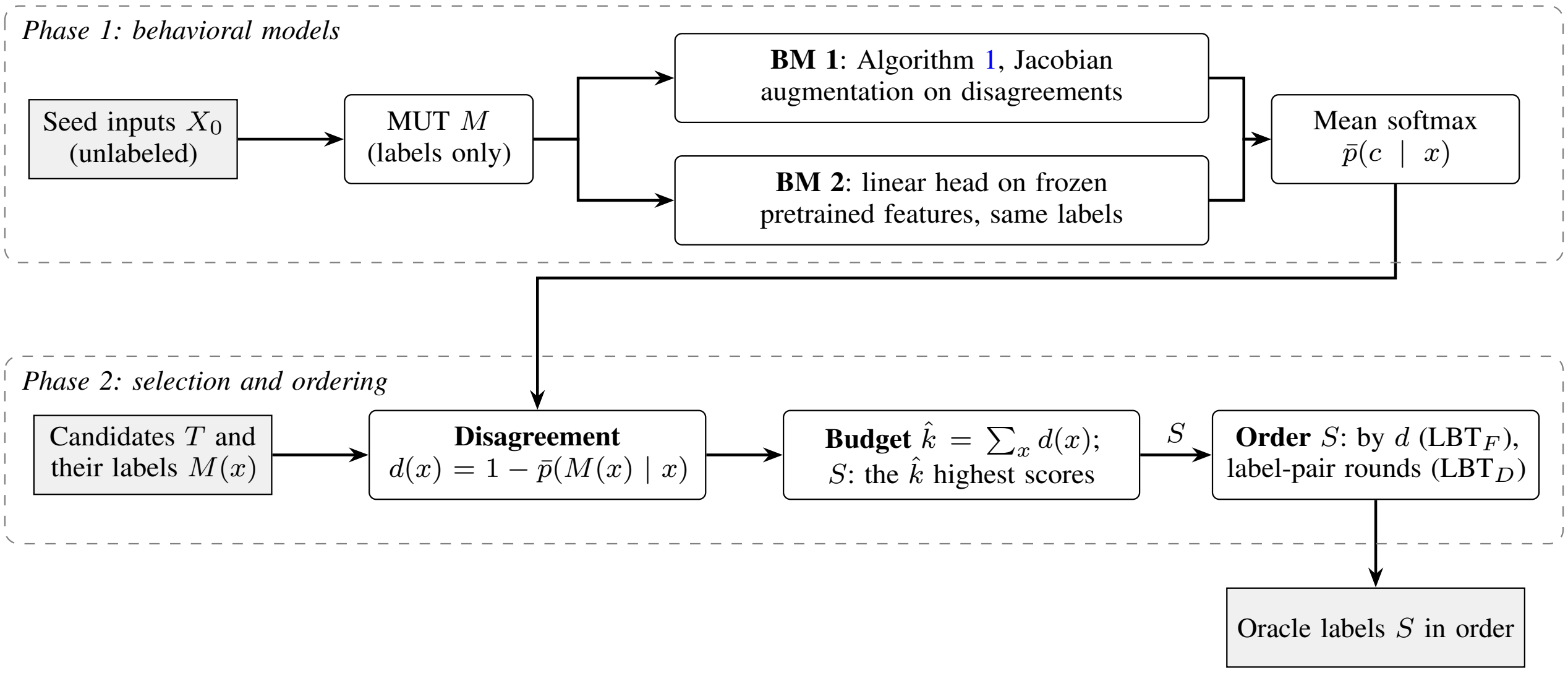
\begin{figure*}[t]
\centering
\resizebox{0.92\textwidth}{!}{%
\begin{tikzpicture}[font=\footnotesize,
  box/.style={draw, rounded corners=2pt, align=center, inner sep=3pt, minimum height=9mm},
  data/.style={draw, fill=gray!12, align=center, inner sep=3pt, minimum height=8mm},
  arr/.style={-{Stealth[length=2mm]}, thick}]
\node[data, text width=19mm] (seed) at (0,0) {Seed inputs $X_0$\\(unlabeled)};
\node[box, text width=17mm] (mut) at (3.1,0) {MUT $M$\\(labels only)};
\node[box, text width=52mm] (bm1) at (8.2,0.62) {\textbf{BM 1}: Algorithm~\ref{alg:behavioral_model_training}, Jacobian augmentation on disagreements};
\node[box, text width=52mm] (bm2) at (8.2,-0.62) {\textbf{BM 2}: linear head on frozen pretrained features, same labels};
\node[box, text width=23mm] (mean) at (12.8,0) {Mean softmax\\$\bar p(c \mid x)$};
\draw[arr] (seed) -- (mut);
\draw[arr] (mut.east) -- ++(0.45,0) |- (bm1.west);
\draw[arr] (mut.east) -- ++(0.45,0) |- (bm2.west);
\draw[arr] (bm1.east) -- ++(0.35,0) |- (mean.west);
\draw[arr] (bm2.east) -- ++(0.35,0) |- (mean.west);
\node[data, text width=22mm] (cand) at (0.2,-3.2) {Candidates $T$ and their labels $M(x)$};
\node[box, text width=32mm] (score) at (4.1,-3.2) {\textbf{Disagreement}\\$d(x) = 1 - \bar p(M(x) \mid x)$};
\node[box, text width=34mm] (budget) at (8.4,-3.2) {\textbf{Budget} $\hat k = \sum_x d(x)$;\\$S$: the $\hat k$ highest scores};
\node[box, text width=31mm] (order) at (12.6,-3.2) {\textbf{Order} $S$: by $d$ (\lbtf), label-pair rounds (\lbtd)};
\node[data] (oracle) at (12.6,-4.95) {Oracle labels $S$ in order};
\draw[arr] (mean.south) -- ++(0,-0.95) -| (score.north);
\draw[arr] (cand) -- (score);
\draw[arr] (score) -- (budget);
\draw[arr] (budget) -- node[above]{$S$} (order);
\draw[arr] (order) -- (oracle);
\draw[dashed, rounded corners=4pt, gray] (-1.3,1.35) rectangle (14.5,-1.25);
\draw[dashed, rounded corners=4pt, gray] (-1.3,-2.2) rectangle (14.5,-4.1);
\node[anchor=north west, font=\footnotesize\itshape] at (-1.25,1.33) {Phase 1: behavioral models};
\node[anchor=north west, font=\footnotesize\itshape] at (-1.25,-2.22) {Phase 2: selection and ordering};
\end{tikzpicture}}
\caption{Overview of LBT. Phase 1 learns two behavioral models from the MUT's labels. Phase 2 uses their disagreement with the MUT's label to score the candidates, set the labeling budget, and order the selection. The oracle labels only the selected inputs, in the order produced.}
\label{fig:process_diagram}
\end{figure*}

LBT consists of two phases (Fig.~\ref{fig:process_diagram}). Phase~1 learns two behavioral models of the MUT from its labels (Section~\ref{sec:bm}). Phase~2 scores each candidate input by the models' disagreement with the MUT's label (Section~\ref{sec:score}), derives a labeling budget and selects that many inputs (Section~\ref{sec:budget}), and orders the selection (Section~\ref{sec:order}).

\subsection{Problem Setting}
\label{sec:setting}

Let $M$ be a classifier over $C$ classes, the model under test (MUT). The tester can query $M$ on any input but observes only its label $M(x)$, not its probabilities or internals. The tester also has unlabeled seed inputs from the input distribution of $M$; ours are drawn from the split on which the MUTs were trained, which testers of a third-party model may not have (Sections~\ref{sec:subjects} and \ref{sec:threats}). Querying is inexpensive, whereas judging an output requires the true label $y(x)$ from a human oracle. Given a set $T$ of $N$ candidate inputs, $x$ is a \emph{fault} if $M(x) \neq y(x)$, and $F \subseteq T$ denotes the faults. The goal is a selection $S \subseteq T$ that contains many faults and whose size sets the labeling budget, together with an order of $S$ in which faults, and faults of different kinds, appear early.

\runin{Origin of the candidates} LBT ranks given candidates and does not generate them. Candidates may be collected in operation, supplied by a third party, or derived by the tester from benign inputs. Testers with label-only access can create natural corruptions themselves, but not the adversarial inputs of our evaluation: FGSM, JSMA, and PGD require the MUT's gradients, and Square requires its probabilities. Our adversarial candidates therefore represent inputs that a party with more access, such as the model's provider or an attacker, has crafted and that the tester receives.

\subsection{Behavioral Models}
\label{sec:bm}

A behavioral model (BM) approximates the MUT's labeling behavior and, unlike the MUT, provides a probability for every class. LBT trains two BMs, each once per MUT.

\runin{BM 1: Jacobian-based augmentation on disagreements} Algorithm~\ref{alg:behavioral_model_training} trains the first BM, $B_1$, whose architecture is smaller than the MUT's (Section~\ref{sec:subjects}). The MUT labels a seed set $X_0$ of unlabeled inputs, drawn class-balanced from the dataset's training split, and a small validation set $X_{val}$ of benign test inputs (line~\ref{alg1:query}). $X_{val}$ requires no ground truth, because it only measures the BM's agreement with the MUT (line~\ref{alg1:sim}). Training stops when the agreement reaches $\tau$ or has not improved for $p$ iterations (line~\ref{alg1:stop}). Otherwise, Jacobian-based dataset augmentation \cite{papernot2017practical} moves every training input in the direction in which the BM's output for the MUT's label changes fastest, $x' = \mathrm{clip}(x + \lambda\, \mathrm{sign}(\nabla_x B_1(x)_{M(x)}))$ (line~\ref{alg1:jac}). Unlike the original augmentation, Algorithm~\ref{alg:behavioral_model_training} adds only the \emph{disagreement samples}, on which $B_1$ and $M$ differ (line~\ref{alg1:add}), concentrating learning near the MUT's decision boundary, where the BM is still wrong. The cost is the number of MUT queries (Table~\ref{tab:bms}).

\begin{algorithm}[t]
\caption{Behavioral model generation (BM 1)}
\label{alg:behavioral_model_training}
\small
\begin{algorithmic}[1]
\Require BM $B_1$, MUT $M$, seed set $X_0$, validation set $X_{val}$, threshold $\tau$, patience $p$, step $\lambda$, iterations $I$
\State $S_{tr} \gets \{(x, M(x)) : x \in X_0\}$; $Y_{val} \gets M(X_{val})$; $best \gets 0$; $stale \gets 0$ \Comment{label queries only} \label{alg1:query}
\For{$i = 1, \dots, I$}
    \State Train $B_1$ on $S_{tr}$; $sim \gets$ agreement of $B_1(X_{val})$ with $Y_{val}$ \label{alg1:sim}
    \State \algorithmicif\ $sim > best$ \algorithmicthen\ $best \gets sim$; $stale \gets 0$ \algorithmicelse\ $stale \gets stale + 1$
    \State \algorithmicif\ $sim \geq \tau$ or $stale \geq p$ \algorithmicthen\ \Return $B_1$ \label{alg1:stop}
    \State $X' \gets \{\mathrm{clip}(x + \lambda\,\mathrm{sign}(\nabla_x B_1(x)_{y})) : (x, y) \in S_{tr}\}$ \Comment{Jacobian augmentation} \label{alg1:jac}
    \State $S_{tr} \gets S_{tr} \cup \{(x', M(x')) : x' \in X', B_1(x') \neq M(x')\}$ \Comment{disagreement samples} \label{alg1:add}
\EndFor
\State \Return $B_1$
\end{algorithmic}
\end{algorithm}

\runin{BM 2: pretrained features at no extra query} A BM trained from scratch on the MUT's labels fits complex datasets poorly (Table~\ref{tab:bms}), whereas pretrained features make label-only copies far more query-efficient \cite{orekondy2019knockoff}. The second BM, $B_2$, is therefore a linear softmax layer on the frozen features of an EfficientNet-B0 \cite{tan2019efficientnet} pretrained on ImageNet \cite{deng2009imagenet}, with inputs resized to $128\times128$. It is trained with one iteration of Algorithm~\ref{alg:behavioral_model_training}, that is, on the MUT's labels of the seed set, which $B_1$ has already obtained. Thus, $B_2$ requires no additional MUT query while providing a differently biased view of the MUT.

\subsection{Disagreement Score}
\label{sec:score}

Learning-based testing searches for inputs on which the learned model and the system under test differ. LBT quantifies this difference for each candidate using the BMs' output for the MUT's label. Let $p_1$ and $p_2$ be the softmax outputs of $B_1$ and $B_2$, and $\bar p = (p_1 + p_2)/2$. The \emph{disagreement score} is
\begin{equation}
d(x) = 1 - \bar p(M(x) \mid x).
\end{equation}
The score is close to 0 if both BMs expect the MUT's label and close to 1 if both consider it unlikely. It requires one MUT query per candidate, for the label that the tester observes anyway, and one execution of each BM. Han et al.~\cite{han2025prediction} use a score of the same form to detect adversarial examples, with an auxiliary model trained for the task instead of models learned from $M$.

\runin{Why disagreement indicates faults} The BMs learn the regularities of the MUT's labeling. If the MUT classifies most seed inputs correctly, they learn few of its individual mistakes; Section~\ref{sec:rq4} examines the opposite case. Moreover, adversarial examples transfer only partly between models \cite{papernot2017practical}. For an input that fools the MUT, the BMs therefore often predict another class, frequently the true one. Because the two BMs differ in architecture and features, an input is less likely to mislead both in the same way as the MUT.

\runin{The MUT's label as the reference} LBT measures the disagreement with $M(x)$ rather than the BMs' own uncertainty, such as $1 - \max_c \bar p(c \mid x)$. The BMs' uncertainty is high near \emph{their} decision boundary, regardless of whether the MUT is wrong, and low where the BMs confidently contradict the MUT, which is where faults are most likely. Section~\ref{sec:rq4} evaluates this choice.

\subsection{Labeling Budget and Selection}
\label{sec:budget}

Ranking techniques do not determine how many inputs to label. LBT suggests a number without any human label. If the BMs' probabilities described the true label, $d(x)$ would be the probability that $M$ misclassifies $x$, and the sum of the scores would be the expected number of faults. We therefore set the budget to
\begin{equation}
\hat k = \mathrm{round}\Bigl(\sum_{x \in T} d(x)\Bigr)
\end{equation}
and select the set $S$ of the $\hat k$ candidates with the highest scores, breaking ties at random.

A second budget counts the \emph{label disagreements}, that is, the candidates on which the label of the BMs, $b(x) = \arg\max_c \bar p(c \mid x)$, differs from the MUT's: $\hat k_c = |\{x \in T : b(x) \neq M(x)\}|$. The two budgets cut the same ranking at different points. In our held-out studies, $\hat k$ is the larger one on every candidate set and misses fewer faults, whereas $\hat k_c$ provides a smaller and more precise selection. LBT uses $\hat k$ by default, because we had fixed it before comparing the two. The BMs only approximate $M$ and are not calibrated for the true label. Whether the budgets are close to $|F|$ is therefore an empirical question (Section~\ref{sec:rq3}). Testers with a fixed budget can ignore both and label the same ranking as far as their budget allows.

\subsection{Ordering the Selection}
\label{sec:order}

LBT provides two orders of $S$:
\begin{itemize}
\item \textbf{\lbtf\ (fault-first)} orders $S$ by descending $d(x)$.
\item \textbf{\lbtd\ (diversity-aware)} interleaves the \lbtf\ order over \emph{label pairs} $(b(x), M(x))$, where $b(x)$ is the label of the BMs. Following the \lbtf\ order, each input receives its occurrence number $c(x) = 0, 1, \dots$ within its pair. Inputs with $c(x) < r$ come first, sorted by $c(x)$ and then by \lbtf\ position, followed by the remaining inputs in \lbtf\ order. With $r = 10$, the first ten rounds take the best remaining input of every pair. The pair approximates the fault type (true label, MUT label), because the BMs often retain the true class where the MUT is fooled.
\end{itemize}
Algorithm~\ref{alg:mutation-selection} summarizes the selection and the ordering.

\begin{algorithm}[t]
\caption{Selection and ordering}
\label{alg:mutation-selection}
\small
\begin{algorithmic}[1]
\Require candidates $T$, MUT labels $M(x)$ for $x \in T$, behavioral models $B_1$, $B_2$, rounds $r$ ($0$: \lbtf)
\State \algorithmicfor\ $x \in T$ \algorithmicdo\ $\bar p(\cdot \mid x) \gets$ mean softmax of $B_1$ and $B_2$; $d(x) \gets 1 - \bar p(M(x) \mid x)$
\State $\hat k \gets \mathrm{round}(\sum_{x \in T} d(x))$ \Comment{labeling budget; alternatively $\hat k_c$}
\State $S \gets$ the $\hat k$ candidates with the highest $d(x)$, in descending order \Comment{\lbtf}
\State \algorithmicif\ $r = 0$ \algorithmicthen\ \Return $S$
\State $c(x) \gets$ number of inputs before $x$ in $S$ with the same pair $(b(x), M(x))$, for $x \in S$
\State \Return the inputs with $c(x) < r$ sorted by $c(x)$, ties in $S$ order, then the others in $S$ order \Comment{\lbtd}
\end{algorithmic}
\end{algorithm}

\section{Experimental Design}
\label{sec:setup}
We evaluate four research questions.
\begin{itemize}
\item \textbf{RQ1 (fault detection).} How does LBT compare in fault detection with techniques that have the same access, and with techniques that have more access to the MUT?
\item \textbf{RQ2 (ordering).} How early does LBT's order reveal faults, and faults of different types?
\item \textbf{RQ3 (labeling budget).} How close are LBT's budgets to the number of faults, and how well do the resulting selections match them?
\item \textbf{RQ4 (training labels and components).} What does it cost to train the BMs on the MUT's labels instead of the ground truth, and how do the two BMs, the reference label, and the label-pair rounds contribute?
\end{itemize}

\subsection{Subjects}
\label{sec:subjects}

We use five image classification datasets that are common in DNN testing \cite{feng2020deepgini, gao2022adaptive, shi2021empirical, li2024datis}: MNIST \cite{deng2012mnist}, Fashion-MNIST \cite{xiao2017fashion}, CIFAR-10 and CIFAR-100 \cite{krizhevsky2009learning}, and SVHN \cite{netzer2011reading}. A ResNet-20 \cite{he2016deep} and a VGG-16 \cite{simonyan2014very} serve as MUTs on each dataset, resulting in ten MUTs (Table~\ref{tab:subjects}). CIFAR-100, with 100 classes, represents a setting in which a label-only BM is difficult to learn. For $B_1$, we use LeNet-5 \cite{lecun1998gradient} on MNIST and Fashion-MNIST, following DeepMutation \cite{ma2018deepmutation}, and ResNet-8 or VGG-8 for the ResNet-20 or VGG-16 MUTs on the other datasets. $B_1$ is smaller than its MUT because it needs to approximate the MUT's decision boundary, not its accuracy. Table~\ref{tab:bms} reports the BMs, the MUT queries used by Algorithm~\ref{alg:behavioral_model_training}, and the agreement of each BM with its MUT.

\runin{Architecture and training of the MUTs} On CIFAR-10, CIFAR-100, and SVHN, ResNet-20 has 16--64 filters per layer and about 0.3 million parameters. On MNIST and Fashion-MNIST, it is a wider residual network with 64--512 filters and 11.2 million parameters. All VGG-16 MUTs start from ImageNet weights, so they share the pretraining data of the features of $B_2$. On MNIST and Fashion-MNIST, VGG-16 upsamples its inputs to $224 \times 224$. Executing many mutants of these two MUTs exceeds our compute budget, so the two comparisons that mutate the MUT exclude them (PRIMA in Section~\ref{sec:comparators} and MUT-LCR in Appendix~\ref{sec:additional}).

\runin{Seed and validation inputs} The 10,000 seed inputs of each MUT are drawn from the training split of its dataset, on which the MUT itself was trained, and the BMs observe only the MUT's labels for them. These labels equal the ground truth on 93--99.6\% of the seed inputs for eight MUTs; the exceptions are ResNet-20 on CIFAR-10 (70\%) and on CIFAR-100 (45\%; Table~\ref{tab:bms}). $B_2$ is trained only on these inputs, as is $B_1$ on MNIST and Fashion-MNIST, where Algorithm~\ref{alg:behavioral_model_training} stops after its first iteration. On CIFAR-10 and CIFAR-100, augmented inputs that only the MUT has labeled constitute more than half of $B_1$'s training set. Section~\ref{sec:rq4} compares LBT with the same BMs trained on ground-truth labels. The 20 validation inputs per class come from the benign test set, whose perturbed versions form the candidate sets. They constitute 2\% of the test images on MNIST, Fashion-MNIST, and CIFAR-10, 0.8\% on SVHN, and 20\% on CIFAR-100, and they only determine when Algorithm~\ref{alg:behavioral_model_training} stops, based on the agreement of the BM with the MUT.

\begin{table*}[t]
\centering
\caption{Subjects: MUT accuracy (\%) on the benign test set and on the candidate sets}
\label{tab:subjects}
\footnotesize
\begin{adjustbox}{max width=\textwidth}
\begin{tabular}{@{}l l c cc cc c@{}}
\toprule
& & & \multicolumn{2}{c}{Dev.} & \multicolumn{2}{c}{Held-out} & Corruptions \\
\cmidrule(lr){4-5} \cmidrule(lr){6-7}
Dataset & MUT & Benign & FGSM & JSMA & Square & PGD-L2 & (6 types) \\
\midrule
MNIST & ResNet-20 & 97.09 & 58.27 & 58.66 & 60.11 & 57.58 & 64.3--72.8 \\
 & VGG-16 & 99.28 & 60.82 & 58.51 & 57.08$^{\dagger}$ & 59.54 & 72.8--77.6 \\
\midrule
F-MNIST & ResNet-20 & 91.51 & 68.91 & 70.04 & 69.37 & 69.69 & 68.1--71.1 \\
 & VGG-16 & 94.28 & 76.25 & 75.18 & 76.92 & 75.63 & 68.9--71.7 \\
\midrule
CIFAR-10 & ResNet-20 & 67.67 & 54.85 & 63.34 & 54.46 & 53.03 & 49.7--52.4 \\
 & VGG-16 & 86.83 & 66.83 & 68.44 & 66.88 & 65.50 & 64.0--67.0 \\
\midrule
SVHN & ResNet-20 & 93.69 & 67.95 & 75.08 & 69.71 & 68.98 & 67.3--75.4 \\
 & VGG-16 & 94.86 & 64.69 & 75.72 & 65.56 & 63.48 & 69.4--72.1 \\
\midrule
CIFAR-100 & ResNet-20 & 41.61 & -- & -- & 33.16 & 32.43 & 29.2--32.5 \\
 & VGG-16 & 59.28 & -- & -- & 44.23 & 45.94 & 44.2 \\
\bottomrule
\end{tabular}
\end{adjustbox}
\tabnote{Each candidate set is a whole test set, attacked or corrupted; the last column gives the range over the MUT's corruption sets (six; five where JPEG cannot reach its target; three on CIFAR-100). $^{\dagger}$Outside the $\pm$2\,pp tolerance of its target (kept and flagged). Five development corruption sets also miss the tolerance (Section~\ref{sec:design}).}
\end{table*}

\begin{table*}[t]
\centering
\caption{Behavioral models}
\label{tab:bms}
\setlength{\tabcolsep}{4pt}
\begin{tabular}{l l c l c r c c c}
\toprule
& & Correct seed & \multicolumn{4}{c}{BM 1 (Algorithm~1)} & BM 2 & \\
\cmidrule(lr){4-7}
Dataset & MUT & labels (\%) & Arch. & Iter. & Queries & Agree & Agree & Both \\
\midrule
MNIST & ResNet-20 & 96.9 & LeNet-5 & 1 & 10,200 & 0.97 & 0.94 & 0.97 \\
 & VGG-16 & 99.4 & LeNet-5 & 1 & 10,200 & 0.98 & 0.96 & 0.99 \\
\midrule
F-MNIST & ResNet-20 & 97.0 & LeNet-5 & 1 & 10,200 & 0.88 & 0.88 & 0.90 \\
 & VGG-16 & 97.6 & LeNet-5 & 1 & 10,200 & 0.89 & 0.90 & 0.92 \\
\midrule
CIFAR-10 & ResNet-20 & 69.7 & ResNet-8 & 6 & 96,957 & 0.65 & 0.70 & 0.73 \\
 & VGG-16 & 99.6 & VGG-8 & 6 & 96,905 & 0.64 & 0.83 & 0.81 \\
\midrule
SVHN & ResNet-20 & 94.0 & ResNet-8 & 2 & 20,200 & 0.82 & 0.61 & 0.84 \\
 & VGG-16 & 99.0 & VGG-8 & 2 & 20,200 & 0.86 & 0.61 & 0.87 \\
\midrule
CIFAR-100 & ResNet-20 & 44.9 & ResNet-8 & 6 & 144,030 & 0.36 & 0.46 & 0.49 \\
 & VGG-16 & 93.1 & VGG-8 & 6 & 177,483 & 0.24 & 0.54 & 0.55 \\
\bottomrule
\end{tabular}
\tabnote{Correct seed labels: share (\%) of the seed inputs that the MUT labels correctly. $B_1$: architecture, iterations and distinct MUT queries of Algorithm~\ref{alg:behavioral_model_training}; $B_2$ is trained on the seed inputs, which $B_1$ has already queried, and needs no further query. Agree: share of benign test inputs on which the label of $B_1$, $B_2$ or their ensemble (Both) equals the MUT's.}
\end{table*}

\subsection{Candidate Inputs and Study Design}
\label{sec:design}

Each candidate set is a whole test set (10,000 inputs; 26,032 for SVHN) transformed by an attack or a corruption, whose strength is bisected until the MUT's accuracy on the set reaches a target ($\pm$2\,pp). Thus, every set contains many faults, but not only faults.
\begin{itemize}
\item \textbf{Attacks.} We use untargeted attacks from ART \cite{art2018}, clipped to $[0,1]$: FGSM \cite{goodfellow2014explaining} and JSMA \cite{papernot2016limitations}, each with one target accuracy per MUT that we carried over from an earlier version of this study (54--76\%, i.e., 60--91\% of the benign accuracy); Square \cite{andriushchenko2020square}, a score-based black-box attack without gradients ($L_\infty$, 100 queries per input); and $L_2$ PGD \cite{madry2018towards} (10 steps). Square and $L_2$ PGD use the FGSM target of the same MUT, and 75\% of the benign accuracy on CIFAR-100.
\item \textbf{Natural corruptions.} Following Hendrycks and Dietterich~\cite{hendrycks2019benchmarking}, we use brightness, pixelation, and JPEG compression, as well as Gaussian noise, Gaussian blur, and contrast reduction, each targeting 75\% of the benign accuracy. JPEG cannot reach the target for three MUTs (MNIST ResNet-20 and VGG-16, and Fashion-MNIST ResNet-20). Because pixelation and JPEG quality have discrete strength levels, five development sets, four of them with pixelation, miss the tolerance by 2.5--8.5\,pp. We retain these sets.
\end{itemize}

\begin{table*}[t]
\centering
\caption{Study design}
\label{tab:design}
\footnotesize
\setlength{\tabcolsep}{4pt}
\begin{adjustbox}{max width=\textwidth}
\begin{tabular}{@{}l l c l r@{}}
\toprule
Role & Inputs & MUTs & Use & Candidate sets \\
\midrule
Development & FGSM, JSMA & 8 & all design choices & 16 \\
Development & brightness, pixelate, JPEG & 8 & design for corruptions & 21 \\
Held-out & Square, $L_2$ PGD & 10 & evaluation & 20 \\
Held-out & noise, blur, contrast & 10 & evaluation (see text) & 30 \\
\bottomrule
\end{tabular}
\end{adjustbox}

\vspace{6pt}
\begin{tabular}{@{}>{\raggedright\arraybackslash}p{4.2cm} >{\raggedright\arraybackslash}p{12cm}@{}}
\toprule
Fixed & Analyses of the held-out studies \\
\midrule
Before the inputs of the study were generated & FDR, APFD$_n$, and diversity; label-pair rounds; standard family; Wilcoxon tests with Holm correction; for the attacks also the two BMs, the label-only family, and the disagreement score (then a comparator) \\ \addlinespace[2pt]
After first results of the study & For the corruptions, the two BMs and the label-only family; for both studies, the method without mutants, AUFC, small budgets, $\hat k_c$, MUT-LCR, and BMs trained on the ground truth \\ \addlinespace[2pt]
After all other results & Budgets on the benign test sets; tests with the MUT as the unit \\
\bottomrule
\end{tabular}
\tabnote{Candidate sets (top) and the time at which the analyses of the held-out studies were fixed (bottom). The 20 held-out attack sets include four on CIFAR-100. The analyses of the second group were written into the protocols before they were computed (for the method without mutants: before the comparators were computed at its budget).}
\end{table*}

\runin{Development and held-out studies} Table~\ref{tab:design} divides the 87 candidate sets into two \emph{development} tracks, on which we made all design choices, and two \emph{held-out} studies, and lists when each analysis was fixed. Each held-out study has a written protocol that fixed the inputs, method, comparators, claims, and analysis before any of its inputs were generated. The protocols also record the deviations: two bug fixes in comparator code, made before any affected result had been read, and one flagged input set. The corruption study was first run with a single BM, the method under test at the time, which failed all three primary claims. The two-BM method was added to its protocol after that analysis had been read, but before any of its numbers on the study existed. A further study with $L_\infty$ PGD, which also covered the two CIFAR-100 MUTs, was used during development and for a retraining check (Appendix~\ref{sec:mutation}).

\runin{Simplification after the held-out studies} The method in the protocols also mutated the BMs and selected inputs with a sequential test on the mutants. The disagreement score without mutants served as one of its label-only comparators. Once all held-out results were known, this comparator had detected more faults and provided a better budget than the version with mutants, and it ordered faults and fault types equally well with the same selection and rounds. We therefore adopted it as our method, replacing the size of the test's selection with the sum of the scores, which we had already analyzed as a budget. The held-out results of this paper thus constitute a \emph{post hoc} evaluation of the simplified method: its score, BMs, and rounds were fixed without the held-out inputs, but the decision to remove the mutants was not. Two observations limit the optimism that this decision can introduce. The development tracks alone favor the same choice (at the same budget, the FDR of the disagreement score is 0.919 vs.\ 0.901 on FGSM and JSMA and 0.922 vs.\ 0.900 on development corruptions), and the original version, described in Appendix~\ref{sec:mutation}, leads to the same conclusions about the standard techniques.

\subsection{Comparators}
\label{sec:comparators}

Every technique ranks the candidate set and is evaluated at LBT's budget, that is, on its first $\hat k$ inputs. We compare LBT with a label-only family, which has exactly LBT's access, and with a standard family, which has more. Both families include random selection. PRIMA serves as an additional reference.

\runin{Standard family (ten techniques and Random)} These techniques are used as published, with the access they require, and indicate what label-only access costs. The family comprises ten published techniques and Random (the mean of 30 permutations). KDE \cite{feinman2017detecting}, DSA \cite{kim2019guiding}, NAC \cite{pei2017deepxplore}, NBC \cite{ma2018deepgauge}, and DATIS \cite{li2024datis} read the MUT's hidden activations and, except for NAC, its training data. DR \cite{feinman2017detecting} executes the MUT with dropout enabled (30 passes). DeepGini \cite{feng2020deepgini}, MaxP \cite{ma2021test}, PE \cite{shannon1948mathematical}, and ATS \cite{gao2022adaptive} read its softmax output. KDE and DSA use the last hidden layer \cite{kim2019guiding}, NAC and NBC the parameters of Feng et al.~\cite{feng2020deepgini}, and ATS and DATIS the authors' code and default settings. We use DATIS without its redundancy elimination, which its authors define only for budgets of 0.1--10\% of the test set. MCP \cite{shen2020multiple}, which reads the softmax output and targets diversity, is reported alongside these techniques but outside the family.

\runin{Label-only family (11 techniques and Random)} These techniques are the alternatives that a tester with label-only access has, and they separate the contribution of our score from that of the BMs. We provide the published techniques with exactly LBT's access: the two BMs, their seed inputs with the MUT's labels, and the MUT's label of every candidate. DeepGini-BM, MaxP-BM, PE-BM, and ATS-BM run on the BMs' mean softmax $\bar p$. MCP-BM uses the class pair ($M(x)$, most probable other class) and the priority $\bar p(c_2) / \bar p(M(x))$. KDE-BM, DSA-BM, NAC-BM, NBC-BM, DR-BM, and DATIS-BM run on each BM's hidden layer, using the seed set as reference data and the MUT's label as the predicted class, and average the rank percentiles of the two BMs.

\runin{PRIMA as a reference} PRIMA \cite{wang2021prioritizing} mutates the MUT and trains a ranker on ground-truth labels, requiring white-box access and labeled data. We implement it as described in its paper, with 9 mutation rules, 135 features, and an XGBoost ranker \cite{chen2016xgboost}, apply 2-fold cross-fitting, and evaluate it on the FGSM and JSMA sets and on the held-out corruption study. It excludes the two MUTs that upsample their inputs (Section~\ref{sec:subjects}).

\subsection{Metrics and Statistics}
\label{sec:metrics}

\runin{Metrics} Let $F_S = S \cap F$. The datasets' labels represent the human oracle and are used only for evaluation. The \emph{fault detection rate} is $\mathrm{FDR} = |F_S| / \min(|S|, |F|)$. The \emph{normalized APFD} \cite{rothermel2001prioritizing, yoo2012regression} is $1 - \frac{\sum_i o_i}{|F_S|\,|S|} + \frac{1}{2|S|}$, with $o_i$ the position of the $i$-th fault in $S$, rescaled from its attainable range $[\frac{|F_S|}{2|S|}, 1 - \frac{|F_S|}{2|S|}]$ to $[0,1]$, so that a random order scores about 0.5. \emph{Fault-type diversity} counts the distinct fault types (true label, MUT label) \cite{gao2022adaptive} within the first $i$ inputs of $S$ and reports the area under this curve relative to an ideal order that reveals a new type with every input.

APFD$_n$ considers only the faults in a method's own selection, penalizing methods that find additional faults late in their ranking. We therefore report two additional measures that credit every fault. \emph{AUFC} is the area under the curve of detected faults over the labeled inputs up to the budget, relative to an order that lists all faults first. The \emph{FDR at small budgets} is the share of faults among the first 1\%, 5\%, and 10\% of the candidates.

\runin{Statistical comparisons} The candidate set is the unit of analysis. We compare LBT with every comparator of a family over a track's sets using paired one-sided Wilcoxon signed-rank tests \cite{wilcoxon1945individual} in both directions, Holm-corrected within the family \cite{holm1979simple}, at $p < 0.05$. As effect size, we report $W$, the share of sets in which LBT outperforms the family's best comparator, with ties counted as one half. Because the four CIFAR-100 attack sets are too few for a test, the tests on held-out attacks use the 16 sets of the other eight MUTs. Candidate sets of the same MUT share its BMs and source images. As a sensitivity analysis, we therefore also average each metric over the sets of a MUT within a study and repeat the tests with the ten MUTs as the units. Ablations use paired two-sided Wilcoxon tests without correction. For the comparison with ground-truth labels in RQ4, we also report a 90\% percentile bootstrap interval of the mean difference, resampling the MUTs with all their sets. Its protocol considers the two versions comparable on a track only if the intervals of FDR and AUFC both lie within $\pm$0.02.

\subsection{Implementation}
\label{sec:impl}

Algorithm~\ref{alg:behavioral_model_training} uses 10,000 seed inputs, 20 validation inputs per class, $\lambda = 0.1$, $\tau = 0.85$, $p = 5$, $I = 6$, 5 epochs per iteration, and a batch size of 20; on SVHN VGG-16, $B_1$ starts with 4 epochs at a learning rate of $10^{-4}$. On one GPU, training takes 30--617\,s for $B_1$ and 16--90\,s for $B_2$. We use TensorFlow/Keras 2.12 \cite{tensorflow2015-whitepaper}, ART 1.18.1 \cite{art2018}, and \texttt{dnn-tip} \cite{weiss2022simple} for DSA and KDE.

\section{Results}
\label{sec:results}
Table~\ref{tab:heldout} reports all methods on the held-out studies, with FDR and the order metrics APFD$_n$ and AUFC for \lbtf\ and diversity for \lbtd. Appendix~\ref{sec:additional} summarizes all tracks, including the development tracks and the CIFAR-100 attack sets.

\begin{table*}[t]
\centering
\caption{All methods on the held-out studies}
\label{tab:heldout}
\setlength{\tabcolsep}{6pt}
\footnotesize
\begin{adjustbox}{max width=\textwidth}
\begin{tabular}{@{}l cccc cccc@{}}
\toprule
& \multicolumn{4}{c}{Square, PGD-L2: 8 MUTs (16 sets)} & \multicolumn{4}{c}{Noise, blur, contrast: 10 MUTs (30 sets)} \\
\cmidrule(lr){2-5} \cmidrule(lr){6-9}
Method & FDR & APFD$_n$ & AUFC & Div. & FDR & APFD$_n$ & AUFC & Div. \\
\midrule
LBT$_F$ (fault-first) & \textbf{0.891} & \textbf{0.848} & \textbf{0.912} & 0.914 & 0.864 & 0.717 & 0.762 & 0.873 \\
LBT$_D$ (label-pair rounds) & \textbf{0.891} & 0.798 & 0.898 & 0.984 & 0.864 & 0.681 & 0.745 & 0.937 \\
\midrule
\multicolumn{9}{l}{\emph{Standard comparators (MUT internals, softmax or training data)}} \\
KDE & 0.555 & 0.602 & 0.523 & 0.909 & 0.739 & 0.600 & 0.605 & 0.836 \\
DSA & 0.714 & 0.619 & 0.685 & 0.874 & 0.824$^{\circ}$ & 0.624 & 0.683$^{\circ}$ & 0.854 \\
NAC & 0.309 & 0.384 & 0.244 & 0.547 & 0.516 & 0.389 & 0.343 & 0.571 \\
NBC & 0.426 & 0.512 & 0.380 & 0.763 & 0.654 & 0.540 & 0.509 & 0.721 \\
DR & 0.704 & 0.584 & 0.658 & 0.873 & 0.810$^{\circ}$ & 0.572 & 0.647 & 0.834 \\
DATIS & 0.741 & 0.718 & 0.750 & 0.761 & 0.859$^{\circ}$ & \textbf{0.740}$^{\circ}$ & \textbf{0.777}$^{\circ}$ & 0.822 \\
DeepGini & 0.717 & 0.642 & 0.695 & 0.913 & \textbf{0.877}$^{\circ}$ & 0.677$^{\circ}$ & 0.753$^{\circ}$ & 0.911 \\
MaxP & 0.716 & 0.665 & 0.704 & 0.907 & \textbf{0.877}$^{\circ}$ & 0.676$^{\circ}$ & 0.753$^{\circ}$ & 0.913 \\
PE & 0.714 & 0.612 & 0.681 & 0.923 & 0.875$^{\circ}$ & 0.674$^{\circ}$ & 0.750$^{\circ}$ & 0.909 \\
ATS & 0.628 & 0.627 & 0.614 & 0.955 & 0.772 & 0.637 & 0.651 & 0.936$^{\circ}$ \\
MCP (gray-box) & 0.574 & 0.611 & 0.557 & 0.961 & 0.746 & 0.612 & 0.616 & 0.922 \\
\midrule
\multicolumn{9}{l}{\emph{Label-only comparators (the access LBT has)}} \\
DeepGini-BM & 0.674 & 0.615 & 0.655 & 0.906 & 0.770 & 0.595 & 0.624 & 0.852 \\
MaxP-BM & 0.673 & 0.620 & 0.656 & 0.904 & 0.764 & 0.591 & 0.617 & 0.850 \\
PE-BM & 0.668 & 0.607 & 0.645 & 0.911 & 0.766 & 0.593 & 0.621 & 0.853 \\
ATS-BM & 0.562 & 0.597 & 0.549 & 0.930 & 0.652 & 0.550 & 0.512 & 0.843 \\
MCP-BM & 0.639 & 0.662 & 0.643 & \textbf{0.990}$^{\circ}$ & 0.727 & 0.608 & 0.600 & \textbf{0.941}$^{\circ}$ \\
KDE-BM & 0.666 & 0.668 & 0.666 & 0.942 & 0.760 & 0.601 & 0.623 & 0.833 \\
DSA-BM & 0.780 & 0.719 & 0.785 & 0.905 & 0.780 & 0.626 & 0.650 & 0.854 \\
NAC-BM & 0.350 & 0.470 & 0.296 & 0.714 & 0.555 & 0.458 & 0.396 & 0.704 \\
NBC-BM & 0.431 & 0.524 & 0.388 & 0.814 & 0.662 & 0.540 & 0.514 & 0.765 \\
DR-BM & 0.630 & 0.556 & 0.588 & 0.889 & 0.681 & 0.517 & 0.517 & 0.794 \\
DATIS-BM & 0.875 & 0.815 & 0.888 & 0.907 & 0.839 & 0.682 & 0.724 & 0.863 \\
\midrule
Random & 0.423 & 0.499 & 0.369 & 0.783 & 0.612 & 0.500 & 0.455 & 0.769 \\
\bottomrule
\end{tabular}
\end{adjustbox}
\tabnote{Means over the candidate sets; every method at LBT's budget. Comparators' diversity is compared with \lbtd\ and their other metrics with \lbtf. Unmarked: significantly worse than LBT; $^{\circ}$: no significant difference; no comparator is significantly better. Bold: column maximum. MCP reads the MUT's softmax and belongs to neither family.}
\end{table*}

\subsection{RQ1: Fault Detection}
\label{sec:rq1}
We compare the fault detection rate of LBT's selection at the same budget, first with techniques that have the same access and then with techniques that have more.

\runin{Techniques with the same access} LBT detects significantly more faults than all 11 adapted techniques and Random in both held-out studies. It achieves an FDR of 0.891 on attacks and 0.864 on corruptions, whereas, for example, DeepGini-BM achieves 0.674 and 0.770. The strongest technique, DATIS-BM, comes close, with 0.875 and 0.839. LBT's lead over DATIS-BM originates primarily from SVHN (0.04 on attacks and 0.09 on corruptions) and CIFAR-100 (0.03 on both), whereas DATIS-BM is slightly better on Fashion-MNIST (by less than 0.01 on both). On Square alone, LBT (0.889) is significantly better than all of them except DATIS-BM (0.877).

\runin{MUTs as the unit of analysis} The result also holds when the candidate sets of a MUT are not treated as independent. When they are averaged per MUT, LBT remains significantly better than all 11 techniques and Random over the ten MUTs, on both studies and in FDR, APFD$_n$, and AUFC. Without CIFAR-100, the differences from DATIS-BM on attacks are no longer significant in FDR ($p = 0.125$, eight MUTs) and AUFC ($p = 0.055$).

\runin{Techniques on the MUT and on the BMs} Running the softmax-based techniques on the BMs instead of the MUT reduces their FDR (DeepGini on attacks: from 0.717 to 0.674), whereas techniques that relate the BMs' features to the MUT's label improve, most notably DATIS (from 0.741 to 0.875).

\runin{Techniques with more access on held-out attacks} LBT is significantly better than all ten standard techniques, although they read the MUT's softmax, internals, or training data. The best of them, DATIS, achieves an FDR of 0.741 ($W = 0.88$). The result is the same with the MUT as the unit, and the four CIFAR-100 sets point in the same direction (0.921 vs.\ 0.889 for DATIS). The advantage originates from $L_2$ PGD (0.893 vs.\ 0.618 for DSA, the best technique there). On Square, the differences are small: LBT achieves 0.889 vs.\ 0.865 for DATIS and 0.863 for DeepGini and MaxP, and is significantly better than only four of the ten techniques.

\runin{Techniques with more access on held-out corruptions} LBT shows no advantage over the best standard techniques on corruptions. MaxP, DeepGini, and PE achieve 0.875--0.877 and DATIS 0.859, compared with 0.864 for LBT. These four techniques, DSA, and DR do not differ significantly from LBT, which is significantly better than the other four (with the MUT as the unit, than two of them). The development tracks exhibit the same pattern (Table~\ref{tab:summary}). PRIMA, which reads the MUT's internals and learns from labeled inputs, detects more faults than LBT on the 24 held-out corruption sets where it runs (0.927 vs.\ 0.874, $p = 0.002$) but fewer on the 12 FGSM and JSMA sets where it runs (0.839 vs.\ 0.907, $p = 0.016$).

\runin{Where LBT helps} The advantage depends on the type of input (Table~\ref{tab:where}). LBT's margin over the best standard technique of each candidate set is positive for every dataset on FGSM and $L_2$ PGD, the attacks that follow the gradient of the MUT's loss. It is close to zero on Square, which perturbs inputs by random search ($-0.02$ to $+0.02$), and mixed on corruptions, ranging from $+0.12$ (MNIST brightness) to $-0.19$ (Fashion-MNIST noise). Section~\ref{sec:discussion} discusses possible explanations.

\begin{table*}[t]
\centering
\caption{Where LBT helps}
\label{tab:where}
\footnotesize
\setlength{\tabcolsep}{3.5pt}
\begin{adjustbox}{max width=\textwidth}
\begin{tabular}{@{}l cccccccccc@{}}
\toprule
& \multicolumn{2}{c}{Dev.} & \multicolumn{3}{c}{Dev.} & \multicolumn{2}{c}{Held-out} & \multicolumn{3}{c}{Held-out} \\
\cmidrule(lr){2-3} \cmidrule(lr){4-6} \cmidrule(lr){7-8} \cmidrule(lr){9-11}
Dataset & FGSM & JSMA & Bright. & Pixel. & JPEG & Square & PGD-L2 & Noise & Blur & Contrast \\
\midrule
MNIST & $+$.13 & $+$.12 & $+$.12 & $+$.04 & -- & $+$.02 & $+$.25 & $+$.00 & $+$.04 & $+$.10 \\
F-MNIST & $+$.29 & $+$.13 & $+$.05 & $+$.03 & $+$.07 & $-$.00 & $+$.30 & $-$.19 & $-$.13 & $-$.02 \\
CIFAR-10 & $+$.16 & $+$.04 & $-$.04 & $-$.04 & $-$.02 & $+$.02 & $+$.17 & $-$.07 & $-$.04 & $-$.06 \\
SVHN & $+$.18 & $+$.00 & $-$.12 & $-$.01 & $-$.06 & $-$.02 & $+$.17 & $-$.01 & $-$.09 & $-$.10 \\
CIFAR-100 & -- & -- & -- & -- & -- & $+$.01 & $+$.04 & $-$.02 & $+$.01 & $+$.00 \\
\bottomrule
\end{tabular}
\end{adjustbox}
\tabnote{Mean margin in FDR of LBT over the best standard comparator of each candidate set (positive: LBT better; --: no such set).}
\end{table*}

\begin{dashedbox}
\textbf{RQ1.} With the same label-only access, LBT detects significantly more faults than all 11 adapted techniques in both held-out studies, although its lead over the strongest one is small (0.891 vs.\ 0.875 on adversarial inputs and 0.864 vs.\ 0.839 on natural corruptions). Compared with ten standard techniques that have more access, LBT detects more faults on adversarial inputs (at most 0.741), mainly due to the gradient attack, and does not differ significantly from the best of them on corruptions. There, PRIMA, with white-box access and labeled data, detects more faults.
\end{dashedbox}

\subsection{RQ2: Ordering}
\label{sec:rq2}
We evaluate the fault-first order \lbtf\ using APFD$_n$ and AUFC, and the diversity-aware order \lbtd\ using fault-type diversity. Diversity is relevant because failure-inducing inputs cluster, and many inputs expose the same fault \cite{chen2005adaptive}.

\runin{Early fault detection on held-out attacks} \lbtf\ achieves an APFD$_n$ of 0.848 and an AUFC of 0.912, significantly higher than those of all 21 techniques of the two families and Random (Table~\ref{tab:heldout}). The four CIFAR-100 sets show the same tendency (AUFC 0.908 vs.\ 0.857 for DATIS and 0.871 for DATIS-BM). On $L_2$ PGD, the AUFC is 0.925 vs.\ 0.628 for DATIS. On Square, it is 0.900 vs.\ 0.872; there, \lbtf\ is significantly better than seven of the ten standard techniques and does not differ significantly from DATIS, DeepGini, and MaxP.

\runin{Early fault detection on held-out corruptions} DATIS achieves a higher mean AUFC than \lbtf\ (0.777 vs.\ 0.762), but neither DATIS nor DeepGini, MaxP, and PE differ significantly from it. \lbtf\ is significantly better than the other standard comparators in APFD$_n$, than all of them except DSA in AUFC, and than all label-only techniques in both metrics. It trails the best standard technique mainly on SVHN, by up to 0.25 for contrast, and on Fashion-MNIST noise (0.16). PRIMA orders the corruption sets where it runs better than \lbtf\ (AUFC 0.863 vs.\ 0.769, $p = 0.003$).

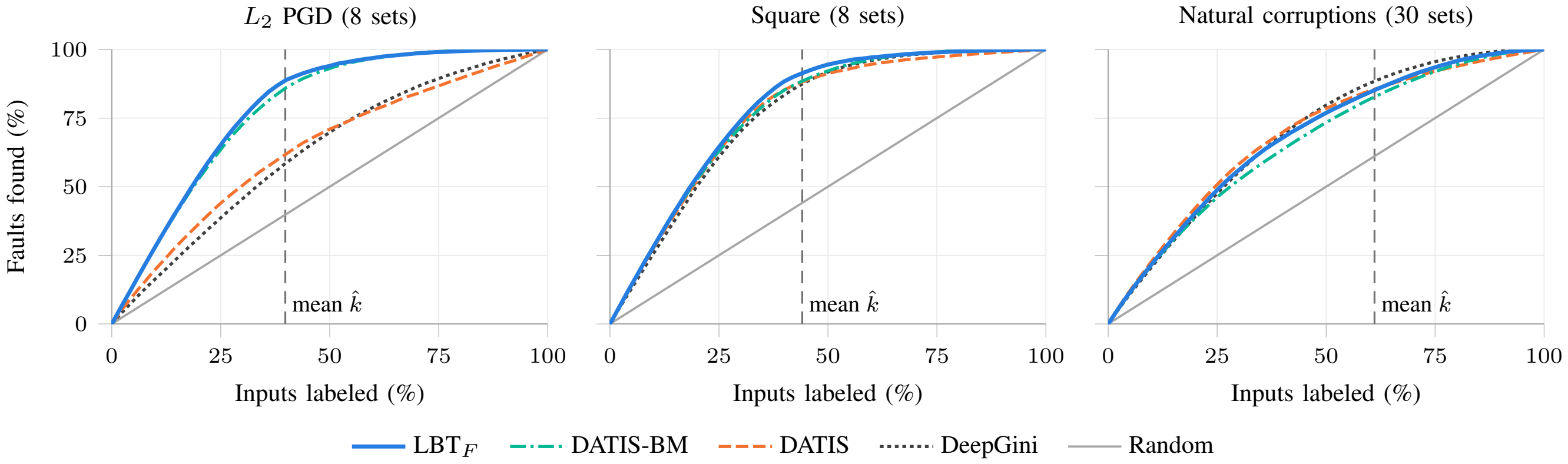
\begin{figure*}[t]
\centering
\begin{tikzpicture}
\begin{groupplot}[group style={group size=3 by 1, horizontal sep=7mm, yticklabels at=edge left}, scale only axis, width=0.27\textwidth, height=0.17\textwidth, xmin=0, xmax=100, ymin=0, ymax=100, xtick={0,25,50,75,100}, ytick={0,25,50,75,100}, figaxis, xlabel={Inputs labeled (\%)}]
\nextgroupplot[title={$L_2$ PGD (8 sets)}, ylabel={Faults found (\%)}, legend to name=curvelegend, legend columns=5, reverse legend]
\addplot[figref, forget plot] coordinates {(39.8,0) (39.8,100)};
\node[anchor=south west, font=\figsmall, inner sep=2pt] at (axis cs:39.8,2) {mean $\hat k$};
\addplot[figrandom] coordinates {(0,0) (100,100)};
\addlegendentry{Random}
\addplot[figink, dash pattern=on 1.2pt off 1.2pt, line width=1.0pt] coordinates {(0,0.0) (2,3.6) (4,6.9) (6,10.2) (8,13.4) (10,16.4) (12,19.4) (14,22.4) (16,25.5) (18,28.5) (20,31.4) (22,34.4) (24,37.2) (26,40.1) (28,42.9) (30,45.6) (32,48.4) (34,51.1) (36,53.7) (38,56.1) (40,58.7) (42,61.0) (44,63.4) (46,65.6) (48,67.7) (50,69.8) (52,71.9) (54,73.8) (56,75.6) (58,77.3) (60,79.0) (62,80.6) (64,82.1) (66,83.6) (68,85.0) (70,86.4) (72,87.7) (74,88.8) (76,90.0) (78,91.1) (80,92.1) (82,93.0) (84,94.0) (86,95.0) (88,95.8) (90,96.6) (92,97.3) (94,98.1) (96,98.8) (98,99.4) (100,100.0)};
\addlegendentry{DeepGini}
\addplot[figorange, dash pattern=on 4pt off 1.5pt, line width=1.0pt] coordinates {(0,0.0) (2,4.5) (4,8.6) (6,12.5) (8,16.2) (10,19.9) (12,23.3) (14,26.9) (16,30.2) (18,33.4) (20,36.5) (22,39.6) (24,42.6) (26,45.4) (28,48.0) (30,50.5) (32,53.0) (34,55.5) (36,57.6) (38,59.8) (40,61.9) (42,64.1) (44,66.1) (46,67.8) (48,69.4) (50,71.0) (52,72.3) (54,73.7) (56,75.2) (58,76.6) (60,77.9) (62,79.1) (64,80.3) (66,81.7) (68,82.9) (70,83.9) (72,85.1) (74,86.2) (76,87.3) (78,88.5) (80,89.5) (82,90.7) (84,91.7) (86,92.8) (88,93.9) (90,94.9) (92,95.8) (94,96.9) (96,98.0) (98,99.0) (100,100.0)};
\addlegendentry{DATIS}
\addplot[figaqua, dash pattern=on 5pt off 1.5pt on 1pt off 1.5pt, line width=1.0pt] coordinates {(0,0.0) (2,5.8) (4,11.4) (6,17.0) (8,22.6) (10,28.0) (12,33.4) (14,38.5) (16,43.5) (18,48.4) (20,53.0) (22,57.3) (24,61.5) (26,65.6) (28,69.3) (30,72.7) (32,75.9) (34,78.7) (36,81.4) (38,83.8) (40,86.1) (42,87.9) (44,89.5) (46,90.8) (48,92.0) (50,93.1) (52,94.1) (54,94.9) (56,95.6) (58,96.2) (60,96.7) (62,97.2) (64,97.7) (66,98.1) (68,98.4) (70,98.7) (72,99.0) (74,99.2) (76,99.3) (78,99.5) (80,99.6) (82,99.7) (84,99.8) (86,99.8) (88,99.9) (90,99.9) (92,99.9) (94,99.9) (96,100.0) (98,100.0) (100,100.0)};
\addlegendentry{DATIS-BM}
\addplot[figblue, solid, line width=1.3pt] coordinates {(0,0.0) (2,5.8) (4,11.4) (6,17.1) (8,22.7) (10,28.2) (12,33.6) (14,38.9) (16,44.0) (18,49.1) (20,54.0) (22,58.7) (24,63.1) (26,67.4) (28,71.4) (30,75.0) (32,78.5) (34,81.7) (36,84.6) (38,86.9) (40,88.9) (42,90.2) (44,91.4) (46,92.4) (48,93.3) (50,94.0) (52,94.9) (54,95.4) (56,96.0) (58,96.5) (60,96.9) (62,97.4) (64,97.7) (66,98.0) (68,98.3) (70,98.6) (72,98.8) (74,99.0) (76,99.1) (78,99.3) (80,99.4) (82,99.5) (84,99.6) (86,99.7) (88,99.8) (90,99.9) (92,99.9) (94,99.9) (96,100.0) (98,100.0) (100,100.0)};
\addlegendentry{\lbtf}
\nextgroupplot[title={Square (8 sets)}]
\addplot[figref, forget plot] coordinates {(44.1,0) (44.1,100)};
\node[anchor=south west, font=\figsmall, inner sep=2pt] at (axis cs:44.1,2) {mean $\hat k$};
\addplot[figrandom] coordinates {(0,0) (100,100)};
\addplot[figink, dash pattern=on 1.2pt off 1.2pt, line width=1.0pt] coordinates {(0,0.0) (2,5.4) (4,10.5) (6,15.6) (8,20.7) (10,25.7) (12,30.7) (14,35.7) (16,40.6) (18,45.5) (20,50.3) (22,54.6) (24,58.9) (26,62.8) (28,66.6) (30,70.2) (32,73.4) (34,76.3) (36,78.8) (38,81.2) (40,83.4) (42,85.5) (44,87.3) (46,89.0) (48,90.5) (50,91.8) (52,92.9) (54,93.8) (56,94.6) (58,95.4) (60,96.0) (62,96.6) (64,97.0) (66,97.5) (68,97.9) (70,98.2) (72,98.4) (74,98.7) (76,98.9) (78,99.1) (80,99.2) (82,99.4) (84,99.5) (86,99.6) (88,99.7) (90,99.8) (92,99.8) (94,99.9) (96,99.9) (98,100.0) (100,100.0)};
\addplot[figorange, dash pattern=on 4pt off 1.5pt, line width=1.0pt] coordinates {(0,0.0) (2,5.7) (4,11.3) (6,16.9) (8,22.3) (10,27.7) (12,32.9) (14,37.9) (16,42.9) (18,47.7) (20,52.2) (22,56.8) (24,61.0) (26,65.1) (28,69.0) (30,72.7) (32,75.9) (34,78.8) (36,81.4) (38,83.5) (40,85.3) (42,86.8) (44,88.1) (46,89.3) (48,90.3) (50,91.2) (52,92.0) (54,92.6) (56,93.3) (58,94.1) (60,94.6) (62,95.1) (64,95.5) (66,95.9) (68,96.3) (70,96.5) (72,96.9) (74,97.1) (76,97.4) (78,97.6) (80,97.9) (82,98.1) (84,98.4) (86,98.6) (88,98.8) (90,99.0) (92,99.2) (94,99.4) (96,99.6) (98,99.8) (100,100.0)};
\addplot[figaqua, dash pattern=on 5pt off 1.5pt on 1pt off 1.5pt, line width=1.0pt] coordinates {(0,0.0) (2,5.8) (4,11.5) (6,17.2) (8,22.7) (10,28.1) (12,33.5) (14,38.6) (16,43.5) (18,48.2) (20,52.7) (22,57.0) (24,61.0) (26,64.8) (28,68.3) (30,71.8) (32,74.9) (34,77.9) (36,80.6) (38,83.1) (40,85.2) (42,86.9) (44,88.4) (46,89.8) (48,91.1) (50,92.2) (52,93.3) (54,94.2) (56,95.0) (58,95.7) (60,96.3) (62,96.9) (64,97.4) (66,97.8) (68,98.2) (70,98.5) (72,98.7) (74,99.0) (76,99.2) (78,99.4) (80,99.5) (82,99.6) (84,99.7) (86,99.8) (88,99.8) (90,99.9) (92,99.9) (94,99.9) (96,100.0) (98,100.0) (100,100.0)};
\addplot[figblue, solid, line width=1.3pt] coordinates {(0,0.0) (2,5.8) (4,11.6) (6,17.2) (8,22.8) (10,28.2) (12,33.6) (14,38.9) (16,43.9) (18,49.0) (20,53.6) (22,58.1) (24,62.4) (26,66.5) (28,70.4) (30,74.1) (32,77.6) (34,80.8) (36,83.6) (38,86.2) (40,88.4) (42,90.0) (44,91.3) (46,92.5) (48,93.6) (50,94.5) (52,95.2) (54,95.8) (56,96.4) (58,96.7) (60,97.1) (62,97.4) (64,97.7) (66,98.0) (68,98.3) (70,98.5) (72,98.7) (74,98.9) (76,99.0) (78,99.2) (80,99.3) (82,99.4) (84,99.5) (86,99.6) (88,99.7) (90,99.8) (92,99.8) (94,99.9) (96,100.0) (98,100.0) (100,100.0)};
\nextgroupplot[title={Natural corruptions (30 sets)}]
\addplot[figref, forget plot] coordinates {(61.1,0) (61.1,100)};
\node[anchor=south west, font=\figsmall, inner sep=2pt] at (axis cs:61.1,2) {mean $\hat k$};
\addplot[figrandom] coordinates {(0,0) (100,100)};
\addplot[figink, dash pattern=on 1.2pt off 1.2pt, line width=1.0pt] coordinates {(0,0.0) (2,4.5) (4,8.8) (6,12.9) (8,16.9) (10,20.8) (12,24.7) (14,28.5) (16,32.1) (18,35.7) (20,39.2) (22,42.6) (24,45.9) (26,49.2) (28,52.3) (30,55.4) (32,58.3) (34,61.2) (36,63.9) (38,66.5) (40,69.0) (42,71.3) (44,73.6) (46,75.7) (48,77.8) (50,79.7) (52,81.5) (54,83.2) (56,84.8) (58,86.3) (60,87.7) (62,89.0) (64,90.3) (66,91.4) (68,92.5) (70,93.4) (72,94.3) (74,95.2) (76,95.9) (78,96.6) (80,97.2) (82,97.8) (84,98.3) (86,98.7) (88,99.1) (90,99.4) (92,99.6) (94,99.8) (96,99.9) (98,100.0) (100,100.0)};
\addplot[figorange, dash pattern=on 4pt off 1.5pt, line width=1.0pt] coordinates {(0,0.0) (2,5.1) (4,9.9) (6,14.4) (8,18.7) (10,22.9) (12,27.0) (14,31.0) (16,34.9) (18,38.6) (20,42.3) (22,45.8) (24,49.2) (26,52.4) (28,55.5) (30,58.3) (32,60.9) (34,63.4) (36,65.6) (38,67.8) (40,69.8) (42,72.0) (44,73.8) (46,75.6) (48,77.1) (50,78.5) (52,79.9) (54,81.3) (56,82.6) (58,83.8) (60,85.0) (62,86.0) (64,87.1) (66,88.0) (68,89.0) (70,89.9) (72,90.8) (74,91.7) (76,92.5) (78,93.2) (80,93.9) (82,94.6) (84,95.3) (86,96.0) (88,96.6) (90,97.2) (92,97.8) (94,98.4) (96,98.9) (98,99.5) (100,100.0)};
\addplot[figaqua, dash pattern=on 5pt off 1.5pt on 1pt off 1.5pt, line width=1.0pt] coordinates {(0,0.0) (2,4.8) (4,9.2) (6,13.5) (8,17.6) (10,21.5) (12,25.2) (14,28.8) (16,32.3) (18,35.5) (20,38.7) (22,41.7) (24,44.7) (26,47.5) (28,50.0) (30,52.5) (32,54.8) (34,57.1) (36,59.3) (38,61.4) (40,63.5) (42,65.6) (44,67.6) (46,69.5) (48,71.5) (50,73.4) (52,75.2) (54,76.9) (56,78.6) (58,80.3) (60,81.9) (62,83.4) (64,84.9) (66,86.3) (68,87.7) (70,88.9) (72,90.2) (74,91.4) (76,92.5) (78,93.6) (80,94.5) (82,95.5) (84,96.3) (86,97.1) (88,97.7) (90,98.4) (92,98.9) (94,99.3) (96,99.7) (98,99.9) (100,100.0)};
\addplot[figblue, solid, line width=1.3pt] coordinates {(0,0.0) (2,4.8) (4,9.4) (6,13.7) (8,17.8) (10,21.8) (12,25.7) (14,29.5) (16,33.2) (18,36.9) (20,40.4) (22,43.8) (24,47.2) (26,50.4) (28,53.4) (30,56.1) (32,58.8) (34,61.3) (36,63.7) (38,65.8) (40,67.8) (42,69.8) (44,71.6) (46,73.4) (48,75.2) (50,76.9) (52,78.5) (54,80.0) (56,81.5) (58,83.0) (60,84.4) (62,85.8) (64,87.1) (66,88.4) (68,89.7) (70,90.9) (72,92.0) (74,93.0) (76,94.0) (78,94.9) (80,95.8) (82,96.6) (84,97.2) (86,97.8) (88,98.3) (90,98.8) (92,99.2) (94,99.5) (96,99.7) (98,99.9) (100,100.0)};
\end{groupplot}
\end{tikzpicture}
\\[2pt]
\pgfplotslegendfromname{curvelegend}
\caption{Share of the faults found as more inputs are labeled, in the order of each technique (mean over the candidate sets of the held-out studies; attacks without CIFAR-100). The dashed line marks the mean budget that LBT proposes.}
\label{fig:curves}
\end{figure*}

\runin{Other budgets} The results are similar at other budgets (Fig.~\ref{fig:curves}). After 30\% of the inputs on $L_2$ PGD, \lbtf\ and DATIS-BM have found 75\% and 73\% of the faults, compared with 51\% for DATIS and 46\% for DeepGini. On Square, \lbtf\ is at most 3.2 percentage points ahead of the better standard technique, and on corruptions, it trails the better one by at most 3.4 points. At 1\%, 5\%, and 10\% of the candidates, \lbtf\ is significantly better than all ten standard techniques on attacks and does not differ significantly from DATIS on corruptions. For example, 97.6\% of the first 5\% of the candidates are faults on attacks with \lbtf\ vs.\ 85.1\% with DATIS, and 80.8\% vs.\ 85.1\% on corruptions. At these small budgets, \lbtf\ has no significant lead over DATIS-BM (97.5\% and 80.1\% at 5\%), but over every other label-only technique. Its advantage over DATIS-BM therefore concerns the faults that are found later.

\runin{Fault-type diversity} With label-pair rounds, \lbtd\ achieves a diversity of 0.984 on held-out attacks, significantly higher than all ten standard techniques (at most 0.955, for ATS), and 0.937 on held-out corruptions, similar to ATS (0.936) and significantly higher than the other nine. The rounds account for this improvement: in \lbtf\ order, the same selection achieves only 0.914 and 0.873 (Table~\ref{tab:heldout}). Among the label-only techniques, only MCP-BM, which also interleaves over class pairs, does not differ significantly in diversity (0.990 and 0.941; it is significantly more diverse on the development tracks), but it detects far fewer faults (FDR on attacks 0.639 vs.\ 0.891). The additional diversity reduces the quality of the fault order. The APFD$_n$ of \lbtd\ is 0.798 instead of 0.848 on attacks, still significantly higher than that of all ten standard techniques, and 0.681 instead of 0.717 on corruptions.

\begin{dashedbox}
\textbf{RQ2.} Over the whole budget, \lbtf\ orders faults better than all label-only techniques in both held-out studies, but at budgets of 1--10\% of the candidates, it does not differ significantly from the strongest one, DATIS-BM. Compared with the standard techniques, \lbtf\ is better than all ten on adversarial inputs at every budget examined, and does not differ significantly from DATIS and the softmax-based techniques on corruptions. \lbtd\ reveals more fault types early than all ten standard techniques on attacks and does not differ significantly from the best of them (ATS) on corruptions, at a cost of about 0.04--0.05 in APFD$_n$.
\end{dashedbox}

\subsection{RQ3: Labeling Budget}
\label{sec:rq3}
\begin{table*}[t]
\centering
\caption{The labeling budget}
\label{tab:budget}
\setlength{\tabcolsep}{5pt}
\footnotesize
\begin{adjustbox}{max width=\textwidth}
\begin{tabular}{@{}l c c ccc ccc@{}}
\toprule
& & & \multicolumn{3}{c}{Error of the budget} & \multicolumn{3}{c}{Selection of size $\hat k$} \\
\cmidrule(lr){4-6} \cmidrule(lr){7-9}
Inputs (sets) & $\hat k/|F|$ (IQR) & $\rho$ & $\hat k$ & Count & Gray-box & Prec. & Recall & F1 \\
\midrule
Dev.: attacks (16) & 1.19 (1.08--1.38) & 0.88 & 0.26 & 0.15 & 0.73 & 0.707 & 0.881 & 0.774 \\
Dev.: corrupt. (21) & 1.71 (1.45--2.06) & 0.69 & 0.54 & 0.26 & 0.61 & 0.527 & 0.876 & 0.645 \\
Held-out: attacks (20) & 1.10 (1.01--1.32) & 0.96 & 0.18 & 0.14 & 0.90 & 0.764 & 0.889 & 0.815 \\
Held-out: corrupt. (30) & 1.65 (1.40--2.13) & 0.78 & 0.51 & 0.25 & 0.56 & 0.538 & 0.863 & 0.650 \\
\bottomrule
\end{tabular}
\end{adjustbox}
\tabnote{$\hat k/|F|$: median and interquartile range over the candidate sets. $\rho$: Spearman correlation of $\hat k$ and $|F|$. Error: mean $|\log(\mathrm{budget}/|F|)|$ of three budgets: $\hat k$; Count, the number of label disagreements $\hat k_c$; and Gray-box, the MUT's expected number of errors by its softmax. Prec., Recall, F1: precision, recall, and F1 of the selection of size $\hat k$.}
\end{table*}

We compare the two label-only budgets with the number of faults $|F|$ and examine how well the resulting selections match the faults (Table~\ref{tab:budget}).

\runin{Sum of the scores} On held-out attacks, $\hat k$ closely follows the number of faults: the median of $\hat k/|F|$ is 1.10 (interquartile range 1.01--1.32), with a rank correlation of 0.96 over the 20 sets. The selection contains 89\% of the faults, and 76\% of the selected inputs are faults. On corruptions, the budget is too high. The median ratio is 1.65, and while recall remains at 86\%, precision decreases to 54\%. The budgets are large in absolute terms, averaging 48\% of the candidates on attacks and 61\% on corruptions, because the candidate sets contain many faults (22--71\% of their inputs).

\runin{Number of label disagreements} The budget $\hat k_c$, similar in spirit to Chen et al.~\cite{chen2021detecting} and Ma et al.~\cite{ma2021selecting}, estimates the number of faults better than $\hat k$, with an error of 0.14 vs.\ 0.18 on attacks (not significant) and 0.25 vs.\ 0.51 on corruptions ($p < 10^{-4}$). It increases precision from 0.764 to 0.877 on attacks and from 0.538 to 0.637 on corruptions, reduces recall from 0.889 to 0.769 and from 0.863 to 0.715, and does not change the F1 significantly ($p \geq 0.63$). Thus, $\hat k$ suits testers who want to miss few faults, and $\hat k_c$ suits testers for whom labeling is expensive.

\runin{Gray-box budget} Testers with access to the MUT's softmax output could instead sum $1 - \max_c p_M(c \mid x)$ over the candidates. This budget is far too low on attacks, because the MUT is overconfident on adversarial inputs (error 0.90, $p < 10^{-5}$), and its error does not differ significantly from that of $\hat k$ on corruptions (0.56).

\begin{figure*}[t]
\centering
\begin{tikzpicture}
\begin{groupplot}[group style={group size=2 by 1, horizontal sep=8mm, yticklabels at=edge left}, width=0.44\textwidth, height=0.27\textwidth, xmin=0, xmax=80, ymin=0, ymax=100, xtick={0,20,40,60,80}, ytick={0,20,40,60,80,100}, figaxis, xlabel={Faults among the candidates (\%)}]
\nextgroupplot[title={LBT's budget $\hat k$}, ylabel={Budget (\% of the candidates)}, legend to name=budgetlegend, legend columns=3]
\addplot[figref, forget plot] coordinates {(0,0) (80,80)};
\addplot[only marks, mark=*, mark size=1.8pt, mark options={fill=figblue, draw=white, line width=0.3pt}] coordinates {(67.6,71.7) (66.8,71.6) (54.1,72.3) (55.8,73.3) (47.0,46.0) (45.5,45.6) (34.5,39.5) (33.1,40.3) (30.3,27.5) (30.6,30.8) (24.4,22.5) (23.1,24.5) (42.4,44.5) (39.9,45.4) (40.5,40.9) (42.9,60.2) (31.0,49.1) (30.3,54.2) (36.5,48.2) (34.4,52.0)};
\addlegendentry{Attacks}
\addplot[only marks, mark=triangle*, mark size=2.2pt, mark options={fill=figorange, draw=white, line width=0.3pt}] coordinates {(70.8,75.8) (67.5,72.1) (69.3,74.0) (55.8,78.2) (55.8,78.2) (55.8,85.4) (47.6,53.4) (50.3,52.1) (50.0,47.3) (34.9,57.0) (34.7,55.1) (36.0,64.2) (31.2,62.3) (29.8,44.7) (31.9,55.1) (29.4,48.7) (30.1,59.9) (31.0,43.9) (27.3,65.3) (27.3,38.0) (27.2,58.6) (25.4,41.6) (24.6,54.8) (26.1,56.6) (30.4,62.3) (31.2,60.8) (30.1,81.9) (27.9,61.8) (30.6,79.7) (29.1,63.2)};
\addlegendentry{Natural corruptions}
\addplot[only marks, mark=square*, mark size=1.8pt, mark options={fill=figaqua, draw=white, line width=0.3pt}] coordinates {(32.4,40.6) (13.2,30.1) (58.4,70.0) (40.7,69.1) (8.5,17.5) (5.7,15.3) (2.9,7.2) (0.7,5.4) (6.3,40.6) (5.1,37.6)};
\addlegendentry{Benign test sets}
\nextgroupplot[title={Count of label disagreements}]
\addplot[figref, forget plot] coordinates {(0,0) (80,80)};
\addplot[only marks, mark=*, mark size=1.8pt, mark options={fill=figblue, draw=white, line width=0.3pt}] coordinates {(67.6,54.8) (66.8,54.6) (54.1,52.1) (55.8,54.2) (47.0,35.9) (45.5,34.6) (34.5,31.6) (33.1,32.4) (30.3,23.6) (30.6,24.8) (24.4,18.0) (23.1,17.4) (42.4,38.3) (39.9,38.5) (40.5,35.0) (42.9,43.6) (31.0,29.5) (30.3,32.1) (36.5,30.1) (34.4,32.1)};
\addplot[only marks, mark=triangle*, mark size=2.2pt, mark options={fill=figorange, draw=white, line width=0.3pt}] coordinates {(70.8,59.5) (67.5,53.7) (69.3,56.8) (55.8,60.5) (55.8,57.1) (55.8,73.2) (47.6,38.4) (50.3,37.5) (50.0,34.1) (34.9,49.5) (34.7,42.9) (36.0,49.0) (31.2,41.6) (29.8,29.6) (31.9,43.0) (29.4,26.9) (30.1,38.7) (31.0,27.2) (27.3,43.0) (27.3,27.9) (27.2,33.1) (25.4,29.3) (24.6,29.6) (26.1,36.6) (30.4,40.4) (31.2,33.7) (30.1,68.6) (27.9,32.6) (30.6,63.5) (29.1,33.7)};
\addplot[only marks, mark=square*, mark size=1.8pt, mark options={fill=figaqua, draw=white, line width=0.3pt}] coordinates {(32.4,26.7) (13.2,18.9) (58.4,51.1) (40.7,44.9) (8.5,9.9) (5.7,8.2) (2.9,2.7) (0.7,1.4) (6.3,15.6) (5.1,12.8)};
\end{groupplot}
\end{tikzpicture}
\\[2pt]
\pgfplotslegendfromname{budgetlegend}
\caption{Budget against the number of faults for LBT's budget $\hat k$ (left) and for the number of label disagreements $\hat k_c$ (right). One mark per candidate set of the held-out studies and per benign test set. On the dashed line, the budget equals the number of faults.}
\label{fig:budget}
\end{figure*}
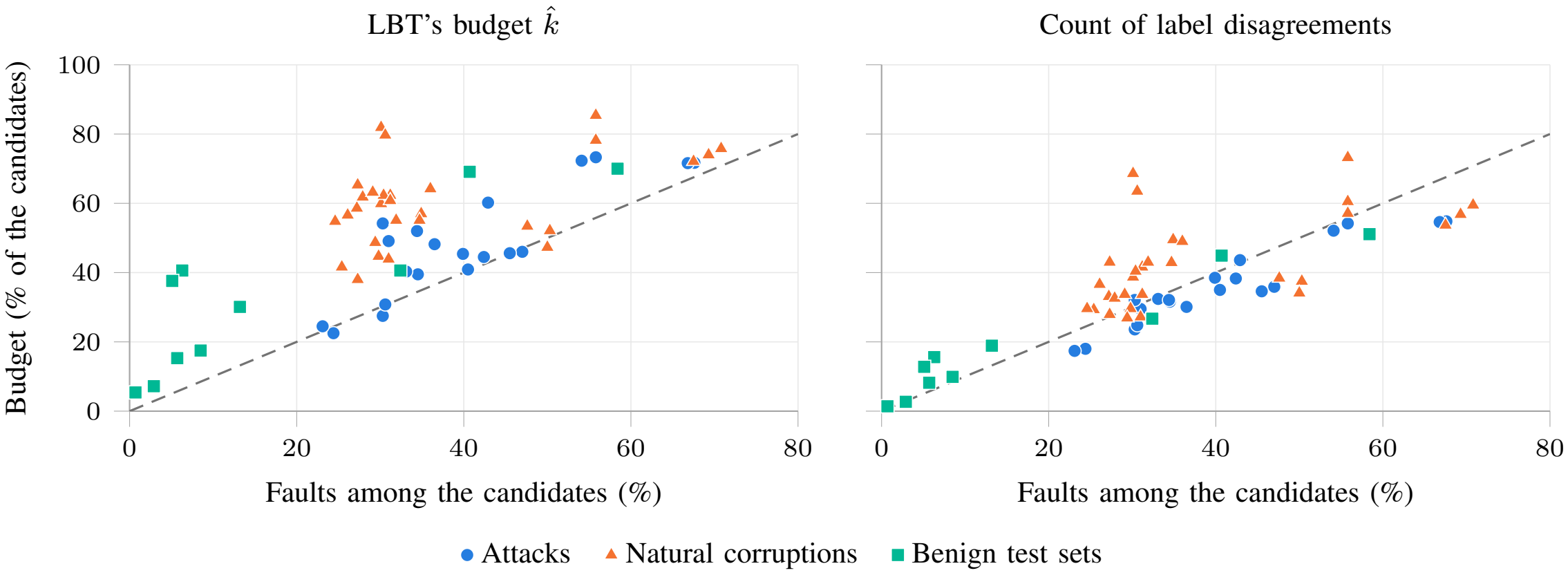

\runin{Where faults are rare} To examine sets with few faults, we compute both budgets for the ten benign test sets, on which the MUTs err on 0.7--58\% of the inputs (Fig.~\ref{fig:budget}). In this setting, $\hat k$ is too high for every MUT, by a factor of 1.2 to 7.4 (median 2.4), and particularly for accurate MUTs, such as those on SVHN (6.4 and 7.3) and MNIST VGG-16 (7.4). The number of label disagreements is closer to the number of faults (factor 0.8--2.5, median 1.3). We did not evaluate the ranking on benign inputs.

\begin{dashedbox}
\textbf{RQ3.} On adversarial inputs, the sum of the scores is close to the number of faults (median ratio 1.10), and the resulting selection contains 89\% of them. On natural corruptions, this budget is about two thirds too high, maintaining recall at the expense of precision; on benign inputs, where faults are rare, it is far too high. The number of label disagreements estimates the number of faults better and provides a smaller, more precise selection with lower recall and a similar F1.
\end{dashedbox}

\subsection{RQ4: Training Labels and Components}
\label{sec:rq4}
\begin{table}[t]
\centering
\caption{Ablation on the held-out studies (means over the candidate sets, all variants at LBT's budget)}
\label{tab:ablation}
\footnotesize
\begin{adjustbox}{max width=\columnwidth}
\begin{tabular}{@{}l ccc ccc@{}}
\toprule
& \multicolumn{3}{c}{Held-out: attacks (20)} & \multicolumn{3}{c}{Held-out: corruptions (30)} \\
\cmidrule(lr){2-4} \cmidrule(lr){5-7}
Variant & FDR & APFD$_n$ & Div. & FDR & APFD$_n$ & Div. \\
\midrule
\lbtf & 0.897 & 0.836 & 0.903 & 0.864 & 0.717 & 0.873 \\
\lbtd\ (10 rounds) & 0.897 & 0.782 & 0.965 & 0.864 & 0.681 & 0.937 \\
\midrule
\quad $B_1$ only & 0.851$^{*}$ & 0.750$^{*}$ & 0.925$^{*}$ & 0.814$^{*}$ & 0.640$^{*}$ & 0.897$^{*}$ \\
\quad $B_2$ only & 0.830$^{*}$ & 0.742$^{*}$ & 0.958 & 0.812 & 0.656$^{*}$ & 0.918$^{*}$ \\
\quad BMs' own label as the reference & 0.711$^{*}$ & 0.626$^{*}$ & 0.878$^{*}$ & 0.764$^{*}$ & 0.591$^{*}$ & 0.850$^{*}$ \\
\midrule
\quad \lbtd, 1 round & -- & 0.827$^{*}$ & 0.950$^{*}$ & -- & 0.708$^{*}$ & 0.910$^{*}$ \\
\quad \lbtd, 5 rounds & -- & 0.803$^{*}$ & 0.962$^{*}$ & -- & 0.693$^{*}$ & 0.931$^{*}$ \\
\quad \lbtd, 20 rounds & -- & 0.745$^{*}$ & 0.966 & -- & 0.664$^{*}$ & 0.941$^{*}$ \\
\quad \lbtd, all rounds & -- & 0.603$^{*}$ & 0.968$^{*}$ & -- & 0.571$^{*}$ & 0.947$^{*}$ \\
\bottomrule
\end{tabular}
\end{adjustbox}
\tabnote{APFD$_n$ is that of \lbtf\ and diversity that of \lbtd, except in the first two rows and the row on the reference label (order by score only) and in the rows on the number of rounds (both of \lbtd). $^{*}$: differs from LBT with 10 rounds (row on the reference label: from \lbtf), paired two-sided Wilcoxon, $p < 0.05$.}
\end{table}

We replace one component at a time (Table~\ref{tab:ablation}) and the labels on which the BMs are trained (Table~\ref{tab:gt}), beginning with the labels.

\begin{table*}[t]
\centering
\caption{LBT compared with the same BMs trained on ground-truth labels (GT), both at LBT's budget}
\label{tab:gt}
\footnotesize
\setlength{\tabcolsep}{5pt}
\begin{adjustbox}{max width=\textwidth}
\begin{tabular}{@{}l ccc ccc@{}}
\toprule
& \multicolumn{3}{c}{FDR} & \multicolumn{3}{c}{AUFC} \\
\cmidrule(lr){2-4} \cmidrule(lr){5-7}
Candidate sets & LBT & GT & 90\% interval & LBT & GT & 90\% interval \\
\midrule
Dev.: FGSM, JSMA (16) & 0.890 & 0.913 & [$-$0.048, $-$0.001] & 0.878 & 0.906$^{*}$ & [$-$0.050, $-$0.008] \\
Dev.: corruptions (21) & 0.877 & 0.893 & [$-$0.047, $+$0.015] & 0.764 & 0.794 & [$-$0.071, $+$0.010] \\
Held-out: attacks (20) & 0.897 & 0.915 & [$-$0.037, $-$0.001] & 0.912 & 0.929$^{*}$ & [$-$0.032, $-$0.005] \\
\quad without CIFAR-100 (16) & 0.891 & 0.905 & [$-$0.034, $+$0.002] & 0.912 & 0.925$^{*}$ & [$-$0.026, $-$0.002] \\
Held-out: corruptions (30) & 0.864 & 0.898$^{*}$ & [$-$0.060, $-$0.010] & 0.762 & 0.814$^{*}$ & [$-$0.081, $-$0.024] \\
\midrule
Attacks, accurate seed labels (16) & 0.908 & 0.910 & -- & 0.914 & 0.920 & -- \\
Attacks, inaccurate seed labels (4) & 0.853 & 0.936 & -- & 0.901 & 0.967 & -- \\
Corruptions, accurate seed labels (24) & 0.875 & 0.891 & -- & 0.741 & 0.780 & -- \\
Corruptions, inaccurate seed labels (6) & 0.822 & 0.926 & -- & 0.845 & 0.948 & -- \\
\bottomrule
\end{tabular}
\end{adjustbox}
\tabnote{Interval: 90\% bootstrap interval of the mean difference LBT $-$ GT. $^{*}$: $p < 0.05$, paired two-sided Wilcoxon test. The lower part splits the held-out sets by the share of seed inputs that the MUT labels correctly: at least 93\% (accurate; eight MUTs), or 70\% and 45\% (inaccurate; ResNet-20 on CIFAR-10 and on CIFAR-100).}
\end{table*}

\runin{The MUT's labels versus the ground truth} To quantify the cost of learning from the MUT's labels, we train the same two BMs on the ground-truth labels of the same seed and validation inputs, with each augmented input inheriting the label of its source and all other settings unchanged. This version requires more than 10,000 human labels per dataset. It resembles PID \cite{han2025prediction}, whose auxiliary model is trained for the task, although we did not run PID itself.

Ground-truth labels provide the better ranking (Table~\ref{tab:gt}). On held-out attacks, the FDR increases from 0.897 to 0.915 ($p = 0.07$) and the AUFC from 0.912 to 0.929 ($p = 0.006$). On held-out corruptions, they increase from 0.864 to 0.898 ($p = 0.005$) and from 0.762 to 0.814 ($p < 0.001$), respectively. Diversity does not change significantly ($p \geq 0.49$). Under the protocol's rule, the ground truth is better on three of the four tracks (on held-out attacks without CIFAR-100, only in the AUFC), while the development corruptions are inconclusive. The same holds with each version at its own budget (F1 0.830 vs.\ 0.815 on attacks and 0.683 vs.\ 0.650 on corruptions) and for each BM alone ($p \leq 0.033$ for the FDR on both studies).

Most of the loss originates from the two MUTs that label many seed inputs incorrectly. For these MUTs, the FDR of LBT is 0.08 lower on attacks and 0.10 lower on corruptions, compared with 0.002 and 0.016 for the other eight, although SVHN ResNet-20 also loses 0.08 on corruptions with 94\% correct seed labels. BMs that learn from wrong labels reproduce some of the MUT's errors, and the disagreement cannot reveal errors that the BMs share. For example, on CIFAR-10 ResNet-20, LBT's BMs agree with the MUT on 73\% of the benign inputs and are correct on 72\%, whereas the BMs trained on the ground truth agree with it on 66\% and are correct on 86\%. We trained the ground-truth version with one seed. Its FDR on FGSM and JSMA (0.913) and on the held-out corruptions outside CIFAR-100 (0.884) lies above the range of LBT's three seeds reported below.

\runin{Two behavioral models} Each BM alone performs worse than both combined. On held-out attacks, the FDR decreases from 0.897 to 0.851 with $B_1$ alone and to 0.830 with $B_2$ alone. On corruptions, it decreases from 0.864 to 0.814 and 0.812; the loss with $B_2$ is not significant in FDR but is significant in APFD$_n$ and diversity. The BMs complement each other: $B_2$ agrees with the MUT substantially better than $B_1$ on CIFAR-10 VGG-16 (0.83 vs.\ 0.64) and CIFAR-100, but worse on SVHN (Table~\ref{tab:bms}). $B_2$ requires no additional query.

\runin{Reference label} Measuring the disagreement with the MUT's label is essential. Replacing this reference with the BMs' own label reduces the score to the BMs' uncertainty (MaxP-BM) and lowers the FDR from 0.897 to 0.711 on attacks and from 0.864 to 0.764 on corruptions, the largest loss in fault detection of any variant.

\runin{Label-pair rounds} Additional rounds increase diversity but weaken the fault order. On held-out attacks, one round achieves a diversity of 0.950 at an APFD$_n$ of 0.827, ten rounds 0.965 at 0.782, and complete interleaving 0.968 at 0.603. Thus, ten rounds, fixed on development data, provide almost the full diversity, while testers who prioritize the fault order can use fewer.

\runin{Seeds} We train both BMs with two additional seeds for the eight non-CIFAR-100 MUTs. On FGSM and JSMA, the FDR ranges from 0.886 to 0.893 over the three seeds, the AUFC from 0.878 to 0.884, and the diversity from 0.980 to 0.984. Variation is slightly larger on held-out corruptions (FDR 0.834--0.859, AUFC 0.719--0.747, and diversity 0.953--0.960 on 24 sets).

\begin{dashedbox}
\textbf{RQ4.} Training the BMs on the MUT's labels instead of the ground truth avoids human labels but lowers the mean FDR by 0.02 on held-out attacks ($p = 0.07$) and by 0.03 on corruptions ($p = 0.005$), mostly for MUTs that label many seed inputs incorrectly. The two BMs and the comparison with the MUT's label provide LBT's detection and ordering effectiveness, while the label-pair rounds provide its diversity. Combining both BMs is better than using either one, and the second requires no additional query.
\end{dashedbox}

\section{Discussion}
\label{sec:discussion}

Our findings demonstrate that effective test input prioritization 
is possible using only the labels returned by a black-box DNN. 
However, the effectiveness of behavioral disagreement depends on 
the nature of the input distribution, the quality of the MUT's 
supervision, and the testing objective. We discuss these factors 
and their implications for practitioners and researchers.

\runin{Behavioral disagreement versus model uncertainty}
The two most effective label-only techniques, LBT and DATIS-BM, 
both measure how strongly the BMs contradict the MUT's predicted 
label. LBT measures this contradiction through the BMs' softmax 
outputs, whereas DATIS-BM uses the labels of neighboring seed 
inputs in the BMs' feature space. Techniques relying solely on 
the uncertainty of the same BMs detect substantially fewer faults 
(FDR at most 0.674 on attacks), as does LBT when the MUT's label 
is removed as the reference (Section~\ref{sec:rq4}). These 
findings suggest that behavioral disagreement, rather than the 
specific mechanism used to quantify it, is the primary source 
of effectiveness. This distinction is important because uncertainty 
characterizes the confidence of an auxiliary model, whereas 
disagreement directly captures inconsistencies with the system 
being tested. LBT provides a computationally simpler realization 
of this principle, requiring neither stored seed features nor 
neighbor searches.

\runin{Effect of distribution shift}
The effectiveness of behavioral disagreement varies substantially 
across input distributions. Gradient-based adversarial attacks 
are optimized against the MUT, often inducing high-confidence 
misclassifications that transfer only partially to other models 
\cite{papernot2017practical}. Such attacks weaken the MUT's 
uncertainty as a fault indicator, a known limitation of 
uncertainty-based selection \cite{hu2025assessing}. The BMs, 
against which these attacks are not optimized, may retain correct 
predictions, making disagreement particularly informative. 
Coverage- and density-based techniques may also struggle to 
distinguish faults when all candidates are perturbed 
\cite{ma2021test,weiss2022simple}. The smaller advantage of LBT 
on Square attacks suggests that its effectiveness depends partly 
on the attack mechanism rather than adversarial perturbation alone.

Natural corruptions, in contrast, are not optimized against a 
specific model and affect both the MUT and the BMs. Consequently, 
disagreement may reflect errors in either model rather than 
faults in the MUT, resulting in lower precision (0.54; 
Table~\ref{tab:budget}). The MUT's own uncertainty remains 
comparatively informative under these conditions. The area under 
the ROC curve for distinguishing faults from non-faults is 
0.930 for behavioral disagreement and 0.799 for the MUT's 
DeepGini score on held-out attacks, compared with 0.798 and 
0.807, respectively, on held-out corruptions. These results 
suggest that greater model access does not necessarily yield 
better prioritization; rather, the usefulness of a testing 
signal depends on how the input distribution affects the models.

\runin{Learning from imperfect supervision}
Faithfully imitating the MUT is not necessarily what makes 
behavioral disagreement effective. BMs trained on ground-truth 
labels exhibit similar or lower agreement with the MUT while 
revealing more of its faults (Section~\ref{sec:rq4}). This 
suggests that their effectiveness arises from differences in 
error behavior rather than their ability to reproduce the MUT's 
decision logic. The primary benefit of MUT-generated labels is 
therefore practical: they replace the need for more than 10,000 
human annotations. However, this benefit comes with a risk of 
inheriting the MUT's errors. The cost of avoiding human labels 
is negligible on adversarial inputs for the more accurate MUTs 
and modest on average for natural corruptions, but becomes 
substantial when the MUT provides unreliable supervision. 
These findings highlight a fundamental trade-off between 
annotation cost and supervision quality in label-only testing.

\runin{Prioritization versus labeling budget estimation}
Effective fault ranking does not necessarily imply accurate 
fault-count estimation. All comparators are evaluated using 
the same budget $\hat{k}$ estimated by LBT. When 
$\hat{k} > |F|$, FDR becomes recall and increases with the 
budget for all techniques. Nevertheless, LBT also outperforms 
the standard techniques on held-out attacks at fixed budgets 
of 1\%, 5\%, and 10\% (Section~\ref{sec:rq2}), indicating that 
its advantage is not solely attributable to the estimated 
budget. Its advantage over the strongest equal-access 
comparator, however, is not statistically significant at these 
smaller budgets. Moreover, disagreement-based budget estimation 
is less reliable under natural corruptions, where disagreement 
frequently occurs on correctly classified inputs. Budget 
estimation should therefore be treated as a distinct testing 
objective rather than a direct consequence of effective 
prioritization.

\runin{Computational and query costs}
Label-only access eliminates the need for model internals and 
human-labeled training data but introduces additional query 
and computational costs. LBT queries the MUT once per candidate, 
while constructing $B_1$ requires 10,200--177,483 additional 
queries. Constructing $B_2$ requires no additional queries 
beyond the shared seed labels. Each BM trains in at most 
approximately ten minutes on a single GPU, and scoring a 
candidate requires one execution of each BM. Because the BMs 
can be reused across candidate sets for the same MUT, their 
construction cost can be amortized over repeated testing. 
Nevertheless, query costs may limit applicability when APIs 
impose financial charges or rate limits. The practical value 
of LBT therefore depends on the relative costs of model 
queries, computation, and human annotation.

\runin{Failure modes and diagnostic signals}
We identify two principal failure modes of behavioral 
disagreement. First, BMs may reproduce the MUT's errors, 
particularly when trained on inaccurate predictions. For 
CIFAR-100 ResNet-20, where only 45\% of the seed labels are 
correct, LBT achieves an FDR of 0.878 on attacks, comparable 
to the best standard technique, whereas ground-truth-trained 
BMs achieve 0.953. Second, BMs may introduce errors that the 
MUT does not make, generating disagreement on correctly 
classified inputs. This occurs particularly under Fashion-MNIST 
noise and on SVHN, reducing precision and inflating the 
estimated labeling budget.

Although testers without ground truth cannot directly distinguish 
these failure modes, agreement on benign inputs may provide a 
diagnostic signal. Across the ten MUTs, benign agreement 
correlates with LBT's FDR advantage over the best standard 
technique on held-out attacks (Spearman $\rho = 0.72$, 
$p = 0.02$), but the correlation is not statistically 
significant for AUFC ($\rho = 0.54$, $p = 0.11$). Given the 
small number of MUTs, this observation should be interpreted 
as an exploratory finding rather than a validated predictor 
of effectiveness.

\runin{Implications for practitioners}
Our findings suggest that the choice of prioritization technique 
should reflect the available model access, supervision quality, 
expected input distribution, and testing objective. Under 
label-only access, behavioral disagreement provides a viable 
alternative to techniques requiring model internals or output 
probabilities. When ground-truth seed labels are available, 
using them to train the BMs is preferable, particularly for 
potentially inaccurate MUTs. When softmax outputs are available 
and natural corruptions are the primary concern, DeepGini or 
MaxP may provide comparable effectiveness without additional 
model training. For testers prioritizing early fault detection, 
we recommend \lbtf, whereas \lbtd\ is more appropriate when 
early exposure to diverse label-pair errors is important. 
Finally, $\hat{k}$ favors fault recall, while the more 
conservative budget $\hat{k}_c$ may be preferable when 
annotation is expensive, natural corruptions are expected, 
or fault prevalence is low (Section~\ref{sec:rq3}).

\runin{Implications for researchers}
Our findings motivate three considerations for future studies. 
First, access restrictions should be treated as an experimental 
factor rather than merely a deployment constraint. DATIS-BM 
outperforms its greater-access counterpart on adversarial 
inputs, demonstrating the importance of including adapted 
equal-access comparators. Second, the source of supervision 
for auxiliary models should be explicitly controlled and 
reported. Comparing MUT-generated and ground-truth labels 
helps distinguish the benefits of behavioral disagreement 
from the consequences of imperfect supervision. Third, 
evaluations should account for different distribution shifts. 
While Zhang et al.~\cite{zhang2026empirical} report that existing selection 
metrics are not highly sensitive to the type of distribution 
shift, our findings reveal substantial differences in the 
relative effectiveness of behavioral disagreement across 
adversarial inputs and natural corruptions. Future evaluations 
should therefore encompass diverse input distributions and 
independently validate finalized techniques using protocols 
established before experimentation.

\section{Threats to Validity}
\label{sec:threats}
\runin{Internal validity} The main threat is that we simplified the method after the held-out results were known (Section~\ref{sec:design}). Its advantage over the original version may therefore be slightly overestimated on the held-out studies. The comparison with the standard techniques depends little on this choice, because both versions lead to the same conclusions. A confirmation on new inputs, with a protocol for the simplified method, would remove this threat. Three further aspects of the design are not isolated. First, the comparison with ground-truth labels uses one seed for these BMs and our own architectures. It is therefore not a direct comparison with PID \cite{han2025prediction}, whose auxiliary models may be stronger. Second, the seed inputs belong to the MUT's training data. Testers without such inputs would use others from the same distribution, for which the MUT's labels may be less accurate. On CIFAR-10 and CIFAR-100, the accuracy of VGG-16 on the seed inputs exceeds its benign test accuracy by 13 and 34\,pp, so our results for these two MUTs may be optimistic; for the other eight, the difference is at most 5.5\,pp. Third, our ablation does not measure the contribution of the Jacobian augmentation of $B_1$, although it accounts for most of the MUT queries on CIFAR-10 and CIFAR-100. Moreover, $B_2$ and all VGG-16 MUTs build on ImageNet pretraining and may therefore share errors that their disagreement cannot reveal.

\runin{Construct validity} The datasets' labels represent the human oracle, and a fault is a misclassification with respect to the original input's label. Strong perturbations can make this label ambiguous, which we limit by tuning the sets to a target accuracy rather than to maximal strength. All candidate sets contain many faults (22--71\% of their inputs). We did not evaluate the ranking where faults are rarer. Evaluating every method at LBT's budget makes FDR partly reflect that budget; APFD$_n$, AUFC, diversity, and the small budgets complement it. Our cost model assumes inexpensive MUT queries. Where queries are paid or rate-limited, the up to 177,483 queries for $B_1$ become relevant.

\runin{Conclusion validity} We use paired tests with Holm correction and a paired effect size, and every candidate set counts once. With 16 to 30 sets per track, small differences may remain undetected, and the absence of a significant difference does not establish equivalence. Sets of the same MUT share its BMs and source images and are thus not fully independent. With the MUT as the unit, the advantage over the label-only techniques persists over the ten MUTs, but the lead over DATIS-BM on attacks is not significant in FDR and AUFC without CIFAR-100 (Section~\ref{sec:rq1}). We varied the BM seeds only for the eight non-CIFAR-100 MUTs, with three seeds.

\runin{External validity and baselines} Our evaluation covers image classification with two families of MUT architectures on five datasets. All attacks require gradients or probabilities, which label-only testers cannot obtain. Our results on adversarial inputs therefore concern inputs crafted by a party with more access (Section~\ref{sec:setting}). We did not evaluate decision-based attacks, which require only labels \cite{brendel2018decision}, adversarial inputs transferred from other models, or attacks optimized against the BMs. We drew the seed and validation inputs class-balanced using the datasets' labels, which played no other role in training; testers without labels would draw them at random or balance them by the MUT's labels. $B_2$ relies on ImageNet features, which suit natural images. Two MUTs are weak: ResNet-20 achieves a benign accuracy of only 67.67\% on CIFAR-10, compared with about 91\% in the original paper \cite{he2016deep}, and 41.61\% on CIFAR-100. On these MUTs, many candidates are faults even without a perturbation, and better-trained MUTs may lead to different results. Other inputs, such as generated ones, may also behave differently. The comparators are our implementations: ports of the authors' code for ATS and DATIS, PRIMA as described in its paper, and \texttt{dnn-tip} for DSA and KDE. DATIS runs without its redundancy elimination, which is undefined at our budgets. The label-only family is our adaptation; we chose the most direct one, and others are possible.

\section{Conclusion}
\label{sec:conclusion}
LBT prioritizes the test inputs of a DNN that exposes only its labels. It trains two behavioral models on these labels and ranks inputs by their disagreement with the MUT's label. Our evaluation shows that LBT detects significantly more faults than 11 techniques with the same access in two held-out studies on adversarial inputs and natural corruptions, although its lead over the strongest one is small. Compared with ten standard techniques that have more access, LBT detects more faults on adversarial inputs, mainly due to the gradient attack, and does not differ significantly from the best of them on corruptions, whereas PRIMA, which uses the MUT's internals and labeled data, detects more faults there. Training the behavioral models on ground-truth labels raises the fault detection rate by 0.02--0.03, which is the price of avoiding human labels. The default labeling budget is close to the number of faults on adversarial inputs but too high on natural corruptions and benign inputs, where the number of label disagreements is the better guide. These findings demonstrate the potential of behavioral models learned from a black box's own labels to guide DNN testing without human-labeled training data. Future work will investigate the simplified method on new attacks and corruptions under a protocol fixed in advance, behavioral models trained on unseen seed inputs or a small number of human labels, and candidate sets with few faults.

\appendices

\section{The Original Version with Mutants}
\label{sec:mutation}
The method in the protocols mutates the BMs and decides on each input with a sequential test. Wang et al.~\cite{wang2019adversarial} introduced this procedure for mutants of the model under test itself. Applying it to mutants of the BMs requires only the MUT's labels.

\runin{Mutants and kill rate} We use three model-level operators of DeepMutation \cite{ma2018deepmutation}: Gaussian Fuzzing (GF) adds noise to a fraction of the weights, Neuron Activation Inverse (NAI) inverts the activation of a fraction of the neurons, and Neuron Switch (NS) swaps neurons within a layer. For $B_2$, they act on the trainable head. A mutant is valid if its labels differ from those of its BM on at most 20\% of the benign inputs. For each operator, 500 valid mutants, 250 per BM, are interleaved into one pool. A mutant $m$ \emph{kills} $x$ if $m(x) \neq M(x)$, and $\pi(x)$ is the probability that a mutant of the pool kills $x$. The benign kill rate $\zeta_h$ is the mean kill rate of the first 100 mutants on benign inputs. The \emph{soft kill} $1 - p_m(M(x) \mid x)$ is the graded counterpart of the kill, with $p_m$ the softmax output of $m$.

\runin{Sequential test} Wald's SPRT \cite{wald2004sequential} executes one mutant after the other on $x$ and decides between $H_0: \pi(x) \geq \zeta_h + \delta$ (select) and $H_1: \pi(x) \leq \zeta_h - \delta$ (discard). After $n$ mutants with $z$ kills, it selects $x$ if the log-likelihood ratio
\begin{equation}
\Lambda_n = z \log\frac{\zeta_h - \delta}{\zeta_h + \delta} + (n - z) \log\frac{1 - \zeta_h + \delta}{1 - \zeta_h - \delta}
\end{equation}
is at most $\log\frac{\beta}{1-\alpha}$, discards it if $\Lambda_n$ is at least $\log\frac{1-\beta}{\alpha}$, and otherwise executes the next mutant. The number of mutants is capped at the number required to decide 90\% of 100 random candidates; undecided inputs are not selected. The bounds $\alpha$ and $\beta$ concern the kill rate relative to benign inputs, not whether $x$ is a fault.

\runin{Settings} The mutation rates for $B_1$ are 0.006 for GF and NAI (GF 0.0005 on Fashion-MNIST) and 0.1 for NS (0.06 on Fashion-MNIST). For $B_2$ and on CIFAR-100, a rate is retained if at least 4 of 100 candidate mutants are valid, and halved otherwise until at least 50 of 100 are. The SPRT uses $\alpha = \beta = 0.055$ and $\delta = 0.01$. Results are averaged over the three operators.

\runin{Claims and their outcome} The protocols state three claims per family for this version: a higher FDR (1) and, for \lbtd, a higher APFD$_n$ (2) and diversity (3) than every comparator of the family, where claim 3 against the standard family names only DeepGini, MaxP, and PE. Against the standard family, all three claims held on held-out attacks (the eight MUTs outside CIFAR-100), whereas only claim 3 held on held-out corruptions. No claim held against the label-only family, which then included the disagreement score without mutants. The simplified method has the same outcome against the standard family. Against the label-only family, it fulfills claim 1 on both studies, but not claims 2 and 3, because \lbtd\ does not order faults significantly better than DATIS-BM and is not significantly more diverse than MCP-BM.

\runin{Effect of the mutants} The mutants provide no practical benefit. Replacing LBT's disagreement score with the mean soft kill of the 500 mutants changes no metric by more than 0.006 on any track. A few of these differences are significant, such as the increase in FDR on held-out attacks (0.900 vs.\ 0.897), but they are too small to matter in practice and require 500 model executions per input instead of two. A likely explanation is that a mutant is a small perturbation of its BM, so the average over many mutants approximately recovers the probability that the BM's softmax output already provides. Using the share of killing mutants as the score reduces the FDR by 0.03--0.05 on every track, because a binary kill discards how strongly a mutant disagrees. The SPRT leaves 8--9\% of the inputs undecided, and the size of its selection is farther from the number of faults than $\hat k$ on both held-out studies (error 0.29 vs.\ 0.18, $p = 0.004$, and 0.64 vs.\ 0.51, $p < 0.001$). In a retraining check on the $L_\infty$ PGD study, the accuracy that the MUT gained by retraining on the selection of the original version did not differ significantly from the gain with any comparator (Holm $p \geq 0.68$).

\section{Additional Results}
\label{sec:additional}
\runin{All tracks} Table~\ref{tab:summary} summarizes LBT and the best comparator of each family on every track.

\begin{table*}[t]
\centering
\caption{Summary over all tracks}
\label{tab:summary}
\footnotesize
\begin{adjustbox}{max width=\textwidth}
\begin{tabular}{l l c l c c l c c}
\toprule
& & & \multicolumn{3}{c}{Standard family (11)} & \multicolumn{3}{c}{Label-only family (12)} \\
\cmidrule(lr){4-6} \cmidrule(lr){7-9}
Inputs (candidate sets) & Metric & LBT & Best (mean) & $>$\,/\,$<$ & $W$ & Best (mean) & $>$\,/\,$<$ & $W$ \\
\midrule
\multirow{5}{*}{\shortstack[l]{Dev.:\\FGSM, JSMA (16)}} & FDR & 0.890 & DATIS (0.727) & 11\,/\,0 & 0.88 & DATIS-BM (0.881) & 11\,/\,0 & 0.62 \\
 & APFD$_n$ (F) & 0.813 & DATIS (0.683) & 11\,/\,0 & 1.00 & DATIS-BM (0.797) & 12\,/\,0 & 0.75 \\
 & APFD$_n$ (D) & 0.765 & DATIS (0.683) & 11\,/\,0 & 0.94 & DATIS-BM (0.797) & 11\,/\,0 & 0.38 \\
 & AUFC (F) & 0.878 & DATIS (0.702) & 11\,/\,0 & 1.00 & DATIS-BM (0.862) & 12\,/\,0 & 0.75 \\
 & Div.\ (D) & 0.980 & ATS (0.951) & 11\,/\,0 & 0.88 & MCP-BM (0.986) & 11\,/\,1 & 0.12 \\
\midrule
\multirow{5}{*}{\shortstack[l]{Dev.:\\brightness, pixelate, JPEG (21)}} & FDR & 0.877 & DeepGini (0.849) & 5\,/\,0 & 0.48 & DATIS-BM (0.840) & 12\,/\,0 & 0.81 \\
 & APFD$_n$ (F) & 0.721 & DATIS (0.728) & 7\,/\,0 & 0.48 & DATIS-BM (0.689) & 11\,/\,0 & 0.62 \\
 & APFD$_n$ (D) & 0.695 & DATIS (0.728) & 5\,/\,0 & 0.38 & DATIS-BM (0.689) & 11\,/\,0 & 0.43 \\
 & AUFC (F) & 0.764 & DATIS (0.741) & 6\,/\,0 & 0.67 & DATIS-BM (0.717) & 12\,/\,0 & 0.81 \\
 & Div.\ (D) & 0.961 & ATS (0.961) & 10\,/\,0 & 0.57 & MCP-BM (0.971) & 11\,/\,1 & 0.10 \\
\midrule
\multirow{5}{*}{\shortstack[l]{Held-out:\\Square, PGD-L2 (16)}} & FDR & 0.891 & DATIS (0.741) & 11\,/\,0 & 0.88 & DATIS-BM (0.875) & 12\,/\,0 & 0.69 \\
 & APFD$_n$ (F) & 0.848 & DATIS (0.718) & 11\,/\,0 & 0.88 & DATIS-BM (0.815) & 12\,/\,0 & 0.88 \\
 & APFD$_n$ (D) & 0.798 & DATIS (0.718) & 11\,/\,0 & 0.69 & DATIS-BM (0.815) & 11\,/\,0 & 0.44 \\
 & AUFC (F) & 0.912 & DATIS (0.750) & 11\,/\,0 & 0.94 & DATIS-BM (0.888) & 12\,/\,0 & 0.69 \\
 & Div.\ (D) & 0.984 & ATS (0.955) & 11\,/\,0 & 0.81 & MCP-BM (0.990) & 11\,/\,0 & 0.19 \\
\midrule
\multirow{5}{*}{\shortstack[l]{Held-out:\\Square, PGD-L2, CIFAR-100 (4)}} & FDR & 0.921 & DATIS (0.889) & -- & 0.75 & DATIS-BM (0.887) & -- & 1.00 \\
 & APFD$_n$ (F) & 0.790 & DATIS (0.724) & -- & 0.50 & DATIS-BM (0.753) & -- & 1.00 \\
 & APFD$_n$ (D) & 0.717 & DATIS (0.724) & -- & 0.50 & DATIS-BM (0.753) & -- & 0.25 \\
 & AUFC (F) & 0.908 & DATIS (0.857) & -- & 0.75 & DATIS-BM (0.871) & -- & 1.00 \\
 & Div.\ (D) & 0.886 & ATS (0.820) & -- & 1.00 & MCP-BM (0.860) & -- & 1.00 \\
\midrule
\multirow{5}{*}{\shortstack[l]{Held-out:\\noise, blur, contrast (30)}} & FDR & 0.864 & MaxP (0.877) & 5\,/\,0 & 0.50 & DATIS-BM (0.839) & 12\,/\,0 & 0.73 \\
 & APFD$_n$ (F) & 0.717 & DATIS (0.740) & 7\,/\,0 & 0.47 & DATIS-BM (0.682) & 12\,/\,0 & 0.83 \\
 & APFD$_n$ (D) & 0.681 & DATIS (0.740) & 5\,/\,0 & 0.33 & DATIS-BM (0.682) & 11\,/\,0 & 0.60 \\
 & AUFC (F) & 0.762 & DATIS (0.777) & 6\,/\,0 & 0.37 & DATIS-BM (0.724) & 12\,/\,0 & 0.80 \\
 & Div.\ (D) & 0.937 & ATS (0.936) & 10\,/\,0 & 0.53 & MCP-BM (0.941) & 11\,/\,0 & 0.40 \\
\bottomrule
\end{tabular}
\end{adjustbox}
\tabnote{Both families include Random. (F): \lbtf; (D): \lbtd; FDR is the same for both. Best: comparator of the family with the highest mean. $>$\,/\,$<$: number of comparators LBT is significantly better / worse than (Holm-corrected one-sided Wilcoxon, $p < 0.05$; --: too few sets for a test). $W$: share of candidate sets in which LBT beats the best comparator (ties count 1/2).}
\end{table*}

\runin{Mutants of the MUT} Wang et al.~\cite{wang2019adversarial} mutate the MUT itself, requiring access to its weights. We re-implemented their approach (MUT-LCR) with 200 mutants for each of the operators GF, NAI, and NS, ranked the inputs by their label change rate, and cut the ranking at LBT's budget. It covers the eight MUTs that do not upsample their inputs, including those on CIFAR-100. On their 16 held-out attack sets, MUT-LCR achieves an FDR of 0.767, compared with 0.906 for LBT ($p < 0.001$). The difference is large on $L_2$ PGD (0.704 vs.\ 0.907, $p = 0.008$) and not significant on Square (0.830 vs.\ 0.904, $p = 0.08$). On the 24 corruption sets, we found no significant difference (0.799 vs.\ 0.874, $p = 0.10$); LBT's higher mean originates largely from MNIST. Used as a detector with its own SPRT, MUT-LCR achieves an F1 of 0.673 on attacks and 0.608 on corruptions, compared with 0.817 and 0.667 for LBT's selection ($p < 0.001$ and $p = 0.04$).

\bibliographystyle{IEEEtran}
\bibliography{references}

\end{document}